\documentclass[aps,prd,preprint,letterpaper,superscriptaddress,nofootinbib,
 amsmath,amssymb,longbibliography]{revtex4-2}
\usepackage{graphicx,xcolor,bm,slashed,needspace,placeins,booktabs,multirow}

\usepackage[unicode,hidelinks]{hyperref}
\newcommand{\Tbc}{T_{bc\bar{b}\bar{c}}}
\newcommand{\GeV}{\mathrm{GeV}}
\newcommand{\as}{\alpha_s}

\hypersetup{pdfauthor={Yu-Dong Zhang and Zai-Fu Jiang},pdftitle={Next-to-leading-order QCD corrections to radiative decays of bc anti-b anti-c tetraquarks into heavy quarkonia}}

\newcommand{\atc}{\bar{\mathbf 3}}
\newcommand{\sixc}{\mathbf 6}
\begin{document}
\raggedbottom
\setlength{\textfloatsep}{14pt plus 2pt minus 2pt}
\clubpenalty=10000
\widowpenalty=10000
\brokenpenalty=3000
\ifdefined\XeTeXversion\fi

\title{\texorpdfstring{Next-to-leading-order QCD corrections to radiative decays\\
of $\Tbc$ tetraquarks into heavy quarkonia}{Next-to-leading-order QCD corrections to radiative decays of bc anti-b anti-c tetraquarks into heavy quarkonia}}
\author{Yu-Dong Zhang}
\email{ydzhang@mails.ccnu.edu.cn}

\author{Zai-Fu Jiang}
\email{200707008@jcut.edu.cn}

\affiliation{Jingchu University of Technology, Jingmen, Hubei 448000, China}
\date{December 30, 2026}
\begin{abstract}
We calculate the next-to-leading-order (NLO) QCD corrections
to the radiative decays of $S$-wave $\Tbc$ tetraquarks into
$J/\psi$, $\Upsilon$, $\eta_c$ and $\eta_b$ within the framework
of nonrelativistic QCD at leading order in the heavy quark
velocities. We obtain complete analytic expressions
for the short-distance coefficients, including all interference
terms between different spin and color configurations. With two sets of matrix elements
from potential models, we find that interference can strongly
suppress the scalar decay widths. For the most copiously
produced tensor state, the NLO corrections at the central scale
enhance the $J/\psi+\gamma$ width by about
$80\%$ in both models. The
enhancement of the $\Upsilon+\gamma$ width is $9\%$ in Model~I
and $40\%$ in Model~II.
The NLO corrections reduce the renormalization scale
dependence of the decay widths in most channels. In
several channels the NLO widths become negative, indicating poor
perturbative convergence. We further combine our branching
fractions with the $\Tbc$ production yields at the LHC. In both models
the largest $\Upsilon+\gamma$ yield comes from a scalar state,
despite the larger production rate of the tensor state.
This channel allows searches for $\Tbc$ states below the
$J/\psi\,\Upsilon$ threshold.
\end{abstract}
\maketitle
\newpage

\def\baselinestretch{1.20}\normalsize
\section{Introduction}\label{sec:intro}

The structures observed in the di-$J/\psi$ invariant mass spectrum
by LHCb, ATLAS and CMS~\cite{LHCb:2020bwg,ATLAS:2023bft,CMS:2023owd,CMS:2026tiu}
have stimulated interest in hadrons containing four heavy quarks.
The CMS angular analysis favors $J^{PC}=2^{++}$ for the three
structures~\cite{CMS:2025fpt}.
A related system is the fully heavy tetraquark with mixed flavors,
$\Tbc$. Its low-lying states have been predicted near the thresholds
for pairs of heavy mesons. Predictions for their positions relative to these
thresholds vary among models~\cite{Liu:2019zuc,Yang:2021zrc,Yang:2021hrb,Wang:2026gch}.
The $J/\psi\,\Upsilon$ final state is of particular interest in
searches for such resonances~\cite{Wu:2024hrv,Agaev:2024qbh}.
Associated production of the two mesons has been measured by
LHCb~\cite{LHCb:2023qgu}.

Radiative decays into a heavy quarkonium and a photon provide
channels complementary to decays into two quarkonia. For fully
charmed tetraquarks, the $J/\psi+\gamma$ channel can remain open
below the $J/\psi\,J/\psi$ threshold~\cite{Yang:2026bjy,Zhang:2026jcy}.
Such decays allow searches for states that cannot be reconstructed
through the di-$J/\psi$ channel.
For $\Tbc$, the corresponding threshold is $J/\psi\,\Upsilon$.
A $C$-even $S$-wave state with
$m_\Upsilon<m_T<m_{J/\psi}+m_\Upsilon$ can decay into both
$J/\psi+\gamma$ and $\Upsilon+\gamma$, while its decay into
$J/\psi\,\Upsilon$ is kinematically forbidden.
These radiative modes therefore extend the accessible mass region
below the $J/\psi\,\Upsilon$ threshold.
One heavy quark pair annihilates, and the final quarkonium
recoils against the photon. The two modes probe different
annihilation amplitudes of the same parent. Both vector mesons can
be reconstructed in their dilepton decay modes, allowing searches
in the $\ell^+\ell^-\gamma$ invariant mass spectrum.

Nonrelativistic QCD (NRQCD) provides a systematic expansion in
$\alpha_s$ and the heavy quark velocities~\cite{Bodwin:1994jh}.
The factorization formalism has been applied to inclusive
production and fragmentation of fully heavy tetraquarks~\cite{Feng:2023agq,Feng:2020riv},
associated production with a photon~\cite{Feng:2020qee,Liang:2025wbt}
and decays into two photons, light hadrons and open
charm~\cite{Sang:2023ncm,Zhang:2023ffe,Liu:2025mxv}.
Yang, Lyu and Long~\cite{Yang:2026bjy} calculated the radiative
decays of $cc\bar c\bar c$, $bb\bar b\bar b$ and $\Tbc$ at tree
level. The next-to-leading-order (NLO) QCD corrections have since
been studied for the systems with a single heavy
flavor~\cite{Zhang:2026jcy,Li:2026wvs}. Related calculations
with two heavy masses include radiative decays of bottomonia into
charmonia~\cite{Zhang:2021ted,Yang:2026kvh,Zhang:2026hgu}.

For a $bc$ pair, both spin zero and spin one are allowed in
each color representation. Several configurations can therefore
contribute to a single decay amplitude. Their relative signs enter
the width through interference terms. The diagonal coefficients
given for $\Tbc$ in Ref.~\cite{Yang:2026bjy} do not determine these
terms. Recently, Feng \textit{et al.}~\cite{Feng:2026lmr} calculated
inclusive $\Tbc$ production at the LHC. They provided two sets
of long-distance matrix elements (LDMEs), including the matrix
elements between different color and spin configurations. These
results allow production and decay to be studied with the same
wave functions at the origin.

In this work we calculate the complete set of short-distance
coefficients (SDCs) for these radiative widths through NLO in
$\alpha_s$ and at leading order (LO) in the velocities. We retain
both heavy quark masses. Since the Born widths are proportional
to $\alpha_s^4$, they depend strongly on the renormalization scale.
We study how the one loop corrections affect this dependence.

The rest of this paper is organized as follows.
Section~\ref{sec:framework} specifies the
operator basis and the matching conditions.
Section~\ref{sec:pert} describes the perturbative calculation.
In Sec.~\ref{sec:results} we compare our LO results with
Ref.~\cite{Yang:2026bjy} and present the NLO coefficients.
Section~\ref{sec:pheno} gives the decay widths and discusses
their implications for searches at the LHC.
Section~\ref{sec:summary} summarizes our results. The Appendix
gives the analytic LO coefficients.

\section{Factorization and matching}\label{sec:framework}
\subsection{Spin and color of the initial state}

We consider a compact tetraquark with vanishing orbital angular
momenta in the three relative coordinates. A color singlet can be
formed from $R\otimes\bar R$, with $R=\atc$ or $\sixc$. For the
ordering $b_i c_j\bar b_k\bar c_l$, the orthonormal color tensors
are~\cite{Feng:2020qee,Liang:2025wbt,Yang:2026bjy}
\begin{equation}
 {\cal C}_{\bar 3}^{ij;kl}
 =\frac{\delta^{ik}\delta^{jl}-\delta^{il}\delta^{jk}}{2\sqrt3},
 \qquad
 {\cal C}_6^{ij;kl}
 =\frac{\delta^{ik}\delta^{jl}+\delta^{il}\delta^{jk}}{2\sqrt6}.
 \label{eq:bc-colors}
\end{equation}
Let $s$ and $t$ be the spins of the diquark and antidiquark, coupled
to total spin $J$. We use the labels of Ref.~\cite{Yang:2026bjy},
\begin{equation}
 |A\rangle_R=\frac{|10\rangle_R-|01\rangle_R}{\sqrt2},\qquad
 |S\rangle_R=\frac{|10\rangle_R+|01\rangle_R}{\sqrt2}.
 \label{eq:basis-axial}
\end{equation}
To specify the phases, take the singlet spin wave function of each
pair to be $(|\uparrow\downarrow\rangle-|\downarrow\uparrow\rangle)/\sqrt2$
and the triplet to have the usual spherical components.
Our $|10\rangle_R$ follows this phase choice, whereas
$|01\rangle_R$ carries an extra minus sign. Thus charge conjugation
interchanges these two kets with a minus sign, and $A$ has $C=+1$.
For $J=0$, we contract the polarization vectors of the spin-one
diquark and antidiquark with $\delta^{ij}/\sqrt3$. In terms of
spin projections, this state is
$(|0,0\rangle-|+,-\rangle-|-,+\rangle)/\sqrt3$.
For $J=1,2$, we use the usual angular momentum coupling coefficients.
These phase choices are the same for both final flavors.

Since $C_\gamma=-1$, a vector quarkonium $V_Q$ selects $C=+1$
and a pseudoscalar $\eta_Q$ selects $C=-1$ for the parent.
For $Q=c,b$, we denote the final quarkonium by $H_Q=V_Q$ or
$\eta_Q$, with $V_c=J/\psi$ and $V_b=\Upsilon(1S)$. We abbreviate
$\Upsilon(1S)$ as $\Upsilon$.
Table~\ref{tab:basis} lists the spin and color configurations for
each decay channel.

\begin{table}[!htbp]
\centering
\caption{Spin and color configurations for each radiative decay channel
($Q=c,b$). The label $R_\sigma$ specifies the diquark color $R$ and
the spin coupling $\sigma$.}
\label{tab:basis}
\small\setlength{\tabcolsep}{12pt}\renewcommand{\arraystretch}{1.28}
\begin{tabular}{@{}ccccc@{}}
\toprule
Channel & $a=1$ & $a=2$ & $a=3$ & $a=4$ \\
\midrule
$\Tbc^{0^{++}}\to V_Q+\gamma$ & $\atc_{00}$ & $\atc_{11}$ & $\sixc_{00}$ & $\sixc_{11}$ \\
$\Tbc^{1^{++}}\to V_Q+\gamma$ & $\atc_A$ & $\sixc_A$ & --- & --- \\
$\Tbc^{1^{+-}}\to\eta_Q+\gamma$ & $\atc_S$ & $\atc_{11}$ & $\sixc_S$ & $\sixc_{11}$ \\
$\Tbc^{2^{++}}\to V_Q+\gamma$ & $\atc_{11}$ & $\sixc_{11}$ & --- & --- \\
\bottomrule
\end{tabular}
\end{table}

\subsection{NRQCD factorization}

For a given $J^{PC}$, let $a$ label the configurations in
Table~\ref{tab:basis} and $n$ distinguish the physical states.
We denote the normalized color and spin tensor of configuration
$a$ with spin projection $m$ by $\mathcal P_{am}$. The matrix
element for a fixed polarization is
\begin{equation}
 L_{na}=4\langle0|{\cal P}_{am}^{\dagger}
 (\psi_b\psi_c\chi_b^\dagger\chi_c^\dagger)
 |\Tbc^{J^{PC}}(n,m)\rangle
 \simeq 4\,\Psi_{na}(\mathbf 0).
 \label{eq:current}
\end{equation}
Here $\psi_Q$ and $\chi_Q^\dagger$ annihilate a heavy quark and
antiquark, respectively. The fields are evaluated at the same
point and the states have nonrelativistic normalization. The last
expression denotes the wave function evaluated at the origin
in all three relative coordinates. Rotational invariance makes $L_{na}$
independent of $m$. We choose the factor 4 so that summing
$|L_{na}|^2$ over polarizations gives
$16(2J+1)|\Psi_{na}(\mathbf 0)|^2$ in the convention of
Ref.~\cite{Yang:2026bjy}. This normalization cancels from the
width in the matching below.

For the final $S$-wave quarkonium, vacuum saturation gives the
polarization summed color singlet LDME
[see Eqs.~(3.20a), (3.20b) and (6.6) of Ref.~\cite{Bodwin:1994jh}]
\begin{equation}
 \langle{\cal O}_H\rangle\simeq 2N_c(2J_H+1)|\Psi_H(\mathbf 0)|^2
 =\frac{N_c(2J_H+1)}{2\pi}|R_H(0)|^2,
 \label{eq:H-ldme}
\end{equation}
where $J_H$ is the spin of $H$. The multiplicity $2J_H+1$ is
3 for $V_Q$ and 1 for $\eta_Q$. Our convention for $L_{na}$ is consistent
with the potential models used below. At leading order in the
velocity expansion, the unpolarized decay width reads
\begin{equation}
\begin{aligned}
 \Gamma[\Tbc^{J^{PC}}(n)\to H+\gamma]
 &=\frac{|\bm k|\langle{\cal O}_H\rangle}{8\pi m_T^2(2J+1)}
 \left[\sum_a c_{aa}L_{na}^2+
       2\sum_{a<b}c_{ab}L_{na}L_{nb}\right],\\
 |\bm k|&=\frac{m_T^2-m_H^2}{2m_T}.
\end{aligned}
\label{eq:mix-width}
\end{equation}
Here $m_T$ and $m_H$ are the hadron masses and $\bm k$ is the
photon momentum in the tetraquark rest frame. The indices $a$ and $b$
label two configurations of the same state $n$. The terms with
$a=b$ enter the first sum. The condition $a<b$ in the second sum
counts each distinct pair once, with the factor of two displayed
explicitly. Only the real symmetric part of the coefficient matrix
contributes to the width. The dimensions of $c_{ab}$, $L_{na}$ and
$\langle{\cal O}_H\rangle$ in powers of mass are $-10$, $9/2$
and $3$, respectively. A change of sign of a basis vector
changes the sign of both its amplitude and its matrix element.
The interference contribution is therefore independent of the
phase convention if the same basis is used throughout.

\subsection{Matching}\label{sec:matching}

We match the amplitude for $bc\bar b\bar c\to Q\bar Q+\gamma$
with all relative momenta set to zero in the hard scattering.
Let $M=m_b+m_c$, $r=m_b/M$, and denote the momenta of the
tetraquark, quarkonium and photon by $P$, $p$ and $k$, respectively.
The masses $m_b$ and $m_c$ are pole masses. To the order in the
velocity expansion considered here,
\begin{align}
 &P=p+k,\qquad P^2=4M^2,\qquad p^2=4m_Q^2,\qquad k^2=0,\nonumber\\
 &p_b=p_{\bar b}=rP/2,\qquad p_c=p_{\bar c}=(1-r)P/2 .
 \label{eq:kinematics}
\end{align}
In particular, $p\cdot k=2(M^2-m_Q^2)$. The phase-space factor $\Phi_H=|\bm k|/(8\pi m_T^2)$ in Eq.~\eqref{eq:mix-width} is
\begin{equation}
 \Phi_{H_c}=\frac{m_b(m_b+2m_c)}{32\pi M^3},\qquad
 \Phi_{H_b}=\frac{m_c(m_c+2m_b)}{32\pi M^3}.
 \label{eq:phases}
\end{equation}
The spin average $1/(2J+1)$ in Eq.~\eqref{eq:mix-width} is
common to the two final flavors.

We contract the open spinor indices with the spin wave functions
defined above. With $\bar u_i u_i=2m_i$, the spin projector for
a pair of constituents of common velocity, after reversing one
fermion line, contains the matrix
\begin{equation}
 \Pi_s(p_i,p_j)=\frac{(\slashed p_i+m_i)\Gamma_s
 (m_j-\slashed p_j)}{2\sqrt{2m_i m_j}}.
 \label{eq:diquark}
\end{equation}
We use $\Gamma_0=\gamma_5$ for the spin singlet and
$\Gamma_1=\slashed\epsilon_s$ for the spin triplet.
For a reversed chain $X$ we use $C^{-1}X^{\rm T}C$, with
$C^{-1}(\gamma^\mu)^{\rm T}C=-\gamma^\mu$~\cite{Yang:2026bjy}.
For the outgoing color singlet we use the projector~\cite{Petrelli:1997ge}
\begin{equation}
 \overline\Pi_H^{ij}=\frac{\delta^{ij}}{\sqrt{N_c}}\,
 \frac{(m_Q-\slashed p/2)\Gamma_H(\slashed p/2+m_Q)}
 {2\sqrt2\,m_Q}.
 \label{eq:quarkonium-projector}
\end{equation}
Here $\Gamma_{\eta_Q}=\gamma_5$ and $\Gamma_{V_Q}=\slashed\epsilon_H^*$,
where $\epsilon_H$ is the polarization vector of $V_Q$ and
$p\cdot\epsilon_H=0$.
For interference between the $S$ and $11$ components of
$\Tbc^{1^{+-}}$, the same initial spin projection couples to a vector on one
side and to an antisymmetric combination of two polarization vectors
on the other. The common initial polarization is summed in
Eq.~\eqref{eq:hard}.

We denote by $\mathcal M_{a,\lambda}$ the amplitude after the spin
and color projections defined above. Here $a$ labels the initial
configuration, and $\lambda$ denotes the initial and final
polarizations. For a fixed
initial polarization, the squared free matrix element of the
current in Eq.~\eqref{eq:current} is $16(2m_b)^2(2m_c)^2$.
For the final pair the corresponding polarization sum is
$2N_c(2J_H+1)(2m_Q)^2$. We thus obtain
\begin{align}
 c_{ab}&=\frac{(2m_T)(2m_H)}
 {16(2m_b)^2(2m_c)^2\,2N_c(2J_H+1)(2m_Q)^2}
 \operatorname{Re}\sum_\lambda
 \mathcal M_{a,\lambda}^*\mathcal M_{b,\lambda}\nonumber\\
 &=\frac{M}{384(2J_H+1)m_b^2m_c^2m_Q}
 \operatorname{Re}\sum_\lambda
 \mathcal M_{a,\lambda}^*\mathcal M_{b,\lambda}.
 \label{eq:hard}
\end{align}
The numerator in the first line converts the hadron states to
relativistic normalization. The two quarks have different flavors,
so that no identical particle factor is required~\cite{Liang:2025wbt}.
Substitution of Eqs.~\eqref{eq:current} and \eqref{eq:H-ldme}
cancels the factors $16$ and $2N_c(2J_H+1)$ in Eq.~\eqref{eq:hard}.
The remaining normalization is $M/(4m_b^2m_c^2m_Q)$, before
the phase space and the spin average.

The sum in Eq.~\eqref{eq:hard} includes all $2J+1$ initial
polarizations. We average over them once in Eq.~\eqref{eq:mix-width}.
For $\Tbc^{2^{++}}\to V_Q+\gamma$, the initial spin average is
$1/5$, whereas the final polarization sum in Eq.~\eqref{eq:H-ldme}
gives a factor of 3. If the tetraquark LDME is summed over polarizations,
it becomes $(2J+1)L_{na}L_{nb}$. In this convention, we divide
$c_{ab}$ by $2J+1$ and retain the initial spin average in
Eq.~\eqref{eq:mix-width}~\cite{Zhang:2026jcy,Li:2026wvs}.

\section{Perturbative calculation}\label{sec:pert}
We generate the diagrams for $bc\bar b\bar c\to Q\bar Q+\gamma$
with FeynArts~\cite{Hahn:2000kx}. For each final heavy flavor,
there are 96 tree level diagrams and 4080 one loop diagrams
before color projection. Of the tree level diagrams, 34 vanish
after projecting the final $Q\bar Q$ pair onto a color singlet,
since their color factors contain $\operatorname{tr}T^a=0$.
The remaining 62 diagrams agree in number with
Ref.~\cite{Yang:2026bjy}.

\begin{figure}[htbp]
 \centering
 \includegraphics[width=\linewidth]{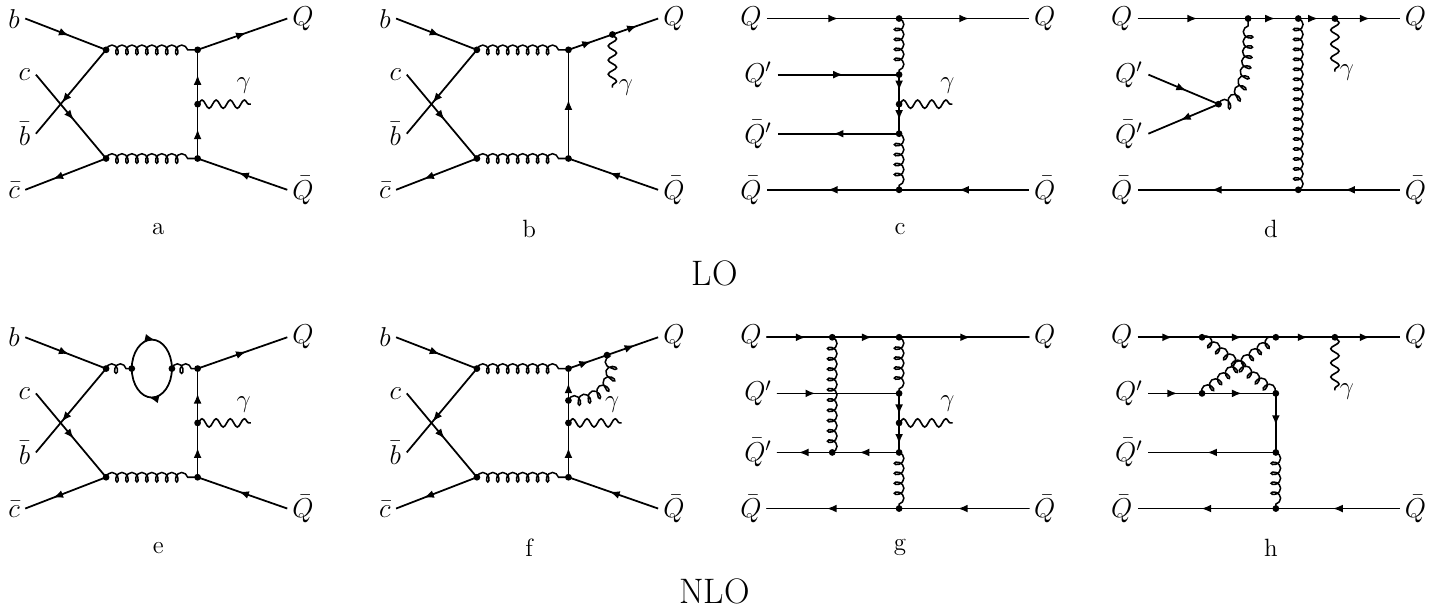}
 \caption{Representative tree level (a--d) and one loop (e--h) diagrams
 for $bc\bar b\bar c\to Q\bar Q+\gamma$. Here $(Q,Q')=(c,b)$ or $(b,c)$.
 Arrows indicate fermion flow. In (g) the left gluon crosses the
 incoming $Q'$ line without a vertex. Panels (a)--(f) and (h) are
 adapted from Fig.~1 of Ref.~\cite{Zhang:2026jcy}.}
 \label{fig:diagrams}
\end{figure}

The amplitudes at tree level and their one loop QCD corrections
are of order $e g_s^4$ and $e g_s^6$, respectively.
The incoming $Q\bar Q$ pair can annihilate or continue into the
outgoing quarkonium. We include both classes of diagrams.
The photon couples to either flavor with $e_c=2/3$ and $e_b=-1/3$
in units of $e$. These charges are included in the amplitudes.
Figure~\ref{fig:diagrams} shows representative tree level and
one loop diagrams.

We use FeynCalc~\cite{Mertig:1990an,Shtabovenko:2023idz} and
FORM~\cite{Ruijl:2017dtg} for the color and Dirac algebra.
At tree level, we evaluate the amplitudes in four dimensions.
We use dimensional regularization with $D=4-2\epsilon$ for
the QCD corrections. We adopt the prescription of 't Hooft and
Veltman and of Breitenlohner and Maison for $\gamma_5$~\cite{tHooft:1972tcz,Breitenlohner:1977hr}. The external momenta
and the Levi-Civita tensor are four dimensional. We retain the
$D$ dependence of the contractions in the amplitudes
and counterterms through the finite term.

At leading order in the velocities we extract the hard contribution
by expanding the integrands in the relative momenta before
integration~\cite{Zhang:2026jcy,Beneke:1997zp}. This procedure
assigns the contributions associated with the binding of the heavy
quarks to the NRQCD matrix elements~\cite{Li:2026wvs,Lee:2010ts}. We reduce the scalar integrals
to master integrals using integration by parts (IBP) identities in FIRE~\cite{Chetyrkin:1981qh,Smirnov:2019qkx} and evaluate the latter
with AMFlow~\cite{Liu:2022chg}. We keep the Feynman $+i0$
prescription. The expansion of each master integral is carried
far enough to include its finite contribution after multiplication
by the corresponding rational coefficient.

For $Q=c,b$, we renormalize the heavy-quark mass and field on shell (OS)
and the strong coupling $\alpha_s$ in the $\overline{\mathrm{MS}}$ scheme.
Writing $Z_i=1+\delta Z_i$, we obtain the one loop counterterms
in Feynman gauge~\cite{Zhang:2005cha,Zhang:2026jcy}
\begin{align}
 \delta Z_{m,Q}^{\mathrm{OS}}
 &=-3C_F\frac{\as}{4\pi}
 \left[\frac{1}{\epsilon_{\mathrm{UV}}}-\gamma_E
 +\ln\frac{4\pi\mu_R^2}{m_Q^2}+\frac43\right],\nonumber\\
 \delta Z_{2,Q}^{\mathrm{OS}}
 &=-C_F\frac{\as}{4\pi}
 \left[\frac{1}{\epsilon_{\mathrm{UV}}}+\frac{2}{\epsilon_{\mathrm{IR}}}
 -3\gamma_E+3\ln\frac{4\pi\mu_R^2}{m_Q^2}+4\right],\nonumber\\
 \delta Z_{\alpha_s}^{\overline{\mathrm{MS}}}
 &=-\beta_0\frac{\as}{4\pi}
 \left[\frac{1}{\epsilon_{\mathrm{UV}}}-\gamma_E+\ln(4\pi)\right].
 \label{eq:ct}
\end{align}
Here $\beta_0=(11C_A-4T_F n_f)/3$ is the one loop coefficient of the
QCD beta function, with $C_A=3$, $C_F=4/3$ and $T_F=1/2$.
We write $n_f=n_l+n_h$, where $n_l$ and $n_h$ count the active
light and heavy quark flavors, respectively.
For a $c\bar c$ final state there are four external charm legs and
two bottom legs. Their field counterterms multiply the Born amplitude
by $2\delta Z_{2,c}+\delta Z_{2,b}$. For a $b\bar b$ final state the
two flavor labels are interchanged. The four powers of $g_s$ give the
coupling counterterm $2\delta Z_{\alpha_s}$ in both cases.

We obtain the mass counterterms by differentiating the internal
heavy quark propagators, including their numerators, with respect
to $m_Q$ and multiplying by $m_Q\delta Z_{m,Q}$. The external momenta
and spin projectors are held fixed.

The superscripts $(0)$ and $(1)$ denote the tree level and
renormalized one loop amplitudes, respectively. Through NLO,
Eq.~\eqref{eq:hard} gives
\begin{equation}
 c_{ab}=\frac{M}{384(2J_H+1)m_b^2m_c^2m_Q}\,
 \operatorname{Re}\sum_\lambda\Bigl[
 \mathcal M_{a,\lambda}^{(0)*}\mathcal M_{b,\lambda}^{(0)}
 +\mathcal M_{a,\lambda}^{(0)*}\mathcal M_{b,\lambda}^{(1)}
 +\mathcal M_{b,\lambda}^{(0)*}\mathcal M_{a,\lambda}^{(1)}
 \Bigr]+\mathcal O(\alpha\alpha_s^6).
 \label{eq:nlo-matching}
\end{equation}
For $a=b$, the two interference terms combine into
$2\operatorname{Re}\sum_\lambda
\mathcal M_{a,\lambda}^{(0)*}\mathcal M_{a,\lambda}^{(1)}$.
For $a\ne b$, both terms must be calculated. The factor of two
in Eq.~\eqref{eq:mix-width} counts the two orderings of distinct
basis states.

With $e^2=4\pi\alpha$ and $g_s^2=4\pi\alpha_s$, we write the
SDCs in the form~\cite{Zhang:2026jcy}
\begin{equation}
 c_{ab}(\mu_R)=\frac{\pi^5\alpha\alpha_s^4(\mu_R)}{m_b^{10}}
 \left[
 c^{(0)}_{ab}
 +\frac{\alpha_s(\mu_R)}{\pi}
 \left(\beta_0 c^{(0)}_{ab}\ln\frac{\mu_R^2}{M^2}+c^{(1)}_{ab}\right)
 +\mathcal O(\alpha_s^2)\right].
 \label{eq:scale}
\end{equation}
The dimensionless coefficients depend on $H$, $J^{PC}$ and
$r$. The finite correction $c^{(1)}_{ab}$ is evaluated at
$\mu_R=M$. Both heavy quark charges are included in the
coefficients since the photon can couple to either flavor.

\needspace{9\baselineskip}
\section{Main results}\label{sec:results}

The analytic expressions for all 24 diagonal and 28 independent
interference coefficients at LO are given in
Eqs.~\eqref{eq:born-rank-one} and \eqref{eq:born-pair} of the Appendix.
For each of the decays $\Tbc^{0^{++}}\to V_Q+\gamma$ and
$\Tbc^{1^{+-}}\to\eta_Q+\gamma$, there is only one independent
helicity amplitude. Consequently, the four diagonal coefficients
fix the magnitudes of the six interference terms. Their signs
depend on the relative phases of the amplitudes.

Our diagonal LO coefficients agree with Ref.~\cite{Yang:2026bjy},
with the apparent typographical error $-932r^2$ in Eq.~(B6)
replaced by $-923r^2$, which reproduces their quoted width.
Using the inputs and width prescription of that reference, we
reproduce the decay widths in Tables~IX and X except for the two
$\Tbc^{2^{++}}\to J/\psi+\gamma$ entries, whose quoted widths
are larger by a factor of $5/3$ associated with the spin average.
To use their polarization summed LDMEs
for pure configurations in Eq.~\eqref{eq:mix-width}, one must
divide them by $2J+1$ to obtain $|L_{na}|^2$.

We also obtain analytic expressions for the NLO
coefficients $c_{ab}^{(1)}$ in terms of master integrals.
Even after simplification, these expressions are too lengthy
to display, so we give only their numerical values. We take
\begin{equation}
 m_b=4.9~\GeV,\qquad m_c=1.5~\GeV,\qquad
 r=49/64 .
 \label{eq:inputs}
\end{equation}
Tables~\ref{tab:charm} and \ref{tab:bottom} list $c_{ab}^{(0)}$
and $c_{ab}^{(1)}$ in Eq.~\eqref{eq:scale} for charmonium and
bottomonium, respectively. Since $m_b\ne m_c$, we give the bottom
and charm loop contributions separately, with multiplicities
$n_b$ and $n_c$. These terms include diagrams in which the photon
couples to a closed heavy quark loop. The corresponding light
quark contribution vanishes for massless $u,d,s$ quarks since
$e_u+e_d+e_s=0$.

We set $n_l=3$ and $n_h=2$, with $n_b=n_c=1$, so that
$\beta_0=23/3$. At $\mu_R=M$, the one loop corrections have
the same sign as the corresponding Born terms for all 16
coefficients with a $J/\psi$ in the final state. The situation
is different for bottomonium. Both diagonal corrections are
negative for $\Tbc^{1^{++}}\to\Upsilon+\gamma$. For
$\Tbc^{2^{++}}\to\Upsilon+\gamma$ the correction is negative
for the antitriplet and positive for the sextet. The effect
on the width of a physical state thus depends on its spin and
color composition and on the interference among its components.

\begin{table}[!htbp]
\centering
\caption{Short-distance coefficients for radiative decays into charmonium. Both coefficients are in units of $10^{2}$. Indices refer to Table~\ref{tab:basis}. The entries have $a\leq b$. For $a<b$ the factor of two in Eq.~\eqref{eq:mix-width} is excluded.}
\label{tab:charm}
\def\baselinestretch{1.0}\small\setlength{\tabcolsep}{5.4pt}\renewcommand{\arraystretch}{1.24}
\resizebox{\linewidth}{!}{\begin{tabular}{@{}ccrl@{}}
\toprule
Channel & $(a,b)$ & $c_{ab}^{(0)}$ & \multicolumn{1}{c}{$c_{ab}^{(1)}$} \\
\midrule
\multirow{10}{*}{$\Tbc^{0^{++}}\to J/\psi+\gamma$} & $(1,1)$ & $303.350$ & $8194.511-657.942n_l-132.207n_b-466.145n_c$ \\
 & $(1,2)$ & $-409.271$ & $-11288.997+939.286n_l+143.213n_b+654.075n_c$ \\
 & $(1,3)$ & $-134.869$ & $-3457.506+287.733n_l+61.479n_b+204.142n_c$ \\
 & $(1,4)$ & $299.833$ & $8841.775-698.210n_l-102.314n_b-482.821n_c$ \\
 & $(2,2)$ & $552.176$ & $15545.415-1336.888n_l-145.786n_b-916.413n_c$ \\
 & $(2,3)$ & $181.961$ & $4768.448-411.147n_l-67.315n_b-286.611n_c$ \\
 & $(2,4)$ & $-404.526$ & $-12159.563+993.016n_l+103.289n_b+676.282n_c$ \\
 & $(3,3)$ & $59.963$ & $1454.613-125.797n_l-28.534n_b-89.381n_c$ \\
 & $(3,4)$ & $-133.305$ & $-3747.433+305.691n_l+48.157n_b+211.592n_c$ \\
 & $(4,4)$ & $296.356$ & $9472.928-737.455n_l-73.096n_b-499.047n_c$ \\
\midrule
\multirow{3}{*}{$\Tbc^{1^{++}}\to J/\psi+\gamma$} & $(1,1)$ & $221.148$ & $5344.298-329.728n_l-290.924n_b-175.493n_c$ \\
 & $(1,2)$ & $-192.412$ & $-4057.920+304.093n_l+235.666n_b+167.779n_c$ \\
 & $(2,2)$ & $170.154$ & $3007.993-286.166n_l-190.626n_b-163.893n_c$ \\
\midrule
\multirow{10}{*}{$\Tbc^{1^{+-}}\to \eta_c+\gamma$} & $(1,1)$ & $4426.684$ & $141800.708-8338.193n_l-3516.841n_b-5659.024n_c$ \\
 & $(1,2)$ & $319.509$ & $-4038.928+520.638n_l-1252.647n_b+93.671n_c$ \\
 & $(1,3)$ & $-1959.644$ & $-71717.920+3599.769n_l+1763.837n_b+2360.898n_c$ \\
 & $(1,4)$ & $-284.258$ & $2721.784-473.106n_l+985.856n_b-63.440n_c$ \\
 & $(2,2)$ & $23.062$ & $-1321.778+118.597n_l-162.506n_b+43.004n_c$ \\
 & $(2,3)$ & $-141.443$ & $1142.404-237.082n_l+569.471n_b-51.881n_c$ \\
 & $(2,4)$ & $-20.517$ & $1113.040-106.227n_l+135.295n_b-36.823n_c$ \\
 & $(3,3)$ & $867.512$ & $35708.278-1553.091n_l-872.455n_b-981.268n_c$ \\
 & $(3,4)$ & $125.838$ & $-630.547+215.312n_l-449.718n_b+37.349n_c$ \\
 & $(4,4)$ & $18.253$ & $-934.273+95.143n_l-112.111n_b+31.483n_c$ \\
\midrule
\multirow{3}{*}{$\Tbc^{2^{++}}\to J/\psi+\gamma$} & $(1,1)$ & $1951.878$ & $40387.621-2877.816n_l-2464.309n_b-2291.123n_c$ \\
 & $(1,2)$ & $-1464.587$ & $-29055.587+2204.580n_l+1812.948n_b+1740.666n_c$ \\
 & $(2,2)$ & $1160.258$ & $21423.420-1836.976n_l-1352.891n_b-1424.394n_c$ \\
\bottomrule
\end{tabular}}
\end{table}

\begin{table}[!htbp]
\centering
\caption{Short-distance coefficients for radiative decays into bottomonium. Both coefficients are in units of $10^{6}$. Indices refer to Table~\ref{tab:basis}. The entries have $a\leq b$. For $a<b$ the factor of two in Eq.~\eqref{eq:mix-width} is excluded.}
\label{tab:bottom}
\def\baselinestretch{1.0}\small\setlength{\tabcolsep}{5.4pt}\renewcommand{\arraystretch}{1.24}
\resizebox{\linewidth}{!}{\begin{tabular}{@{}ccrl@{}}
\toprule
Channel & $(a,b)$ & $c_{ab}^{(0)}$ & \multicolumn{1}{c}{$c_{ab}^{(1)}$} \\
\midrule
\multirow{10}{*}{$\Tbc^{0^{++}}\to \Upsilon+\gamma$} & $(1,1)$ & $198.761$ & $3338.804-584.063n_l-68.761n_b-380.218n_c$ \\
 & $(1,2)$ & $-268.427$ & $-7037.592+803.293n_l+91.779n_b+489.855n_c$ \\
 & $(1,3)$ & $-93.347$ & $-2703.394+267.872n_l+32.262n_b+180.062n_c$ \\
 & $(1,4)$ & $213.850$ & $5138.903-642.609n_l-73.196n_b-391.097n_c$ \\
 & $(2,2)$ & $362.511$ & $12919.071-1104.451n_l-122.485n_b-629.636n_c$ \\
 & $(2,3)$ & $126.065$ & $4838.451-368.578n_l-43.062n_b-232.075n_c$ \\
 & $(2,4)$ & $-288.806$ & $-9660.591+883.461n_l+97.686n_b+502.753n_c$ \\
 & $(3,3)$ & $43.840$ & $1802.843-122.785n_l-15.137n_b-85.267n_c$ \\
 & $(3,4)$ & $-100.434$ & $-3634.994+294.880n_l+34.343n_b+185.284n_c$ \\
 & $(4,4)$ & $230.085$ & $7193.078-706.678n_l-77.908n_b-401.437n_c$ \\
\midrule
\multirow{3}{*}{$\Tbc^{1^{++}}\to \Upsilon+\gamma$} & $(1,1)$ & $35.645$ & $-656.280-93.910n_l-13.249n_b-97.515n_c$ \\
 & $(1,2)$ & $-14.407$ & $-246.203+35.030n_l+5.480n_b+44.781n_c$ \\
 & $(2,2)$ & $13.254$ & $42.816-37.084n_l-4.835n_b-34.263n_c$ \\
\midrule
\multirow{10}{*}{$\Tbc^{1^{+-}}\to \eta_b+\gamma$} & $(1,1)$ & $1377.627$ & $32113.870-4046.688n_l-474.570n_b-2770.985n_c$ \\
 & $(1,2)$ & $746.782$ & $26927.336-2287.212n_l-246.179n_b-1271.255n_c$ \\
 & $(1,3)$ & $-925.805$ & $-28310.739+2715.080n_l+318.742n_b+1864.389n_c$ \\
 & $(1,4)$ & $-552.993$ & $-15001.964+1696.629n_l+182.560n_b+944.998n_c$ \\
 & $(2,2)$ & $404.814$ & $19756.820-1290.581n_l-127.444n_b-563.989n_c$ \\
 & $(2,3)$ & $-501.859$ & $-21743.748+1534.681n_l+165.340n_b+855.516n_c$ \\
 & $(2,4)$ & $-299.765$ & $-11953.297+957.274n_l+94.516n_b+419.603n_c$ \\
 & $(3,3)$ & $622.168$ & $23547.911-1821.647n_l-214.081n_b-1254.406n_c$ \\
 & $(3,4)$ & $371.627$ & $12782.954-1138.413n_l-122.612n_b-635.952n_c$ \\
 & $(4,4)$ & $221.976$ & $6869.367-710.045n_l-70.095n_b-312.175n_c$ \\
\midrule
\multirow{3}{*}{$\Tbc^{2^{++}}\to \Upsilon+\gamma$} & $(1,1)$ & $100.319$ & $232.240-269.829n_l-36.870n_b-282.338n_c$ \\
 & $(1,2)$ & $-102.259$ & $-1767.368+284.175n_l+37.228n_b+273.907n_c$ \\
 & $(2,2)$ & $127.283$ & $2772.827-372.791n_l-45.591n_b-306.593n_c$ \\
\bottomrule
\end{tabular}}
\end{table}

\FloatBarrier
\section{Phenomenology and discussion}\label{sec:pheno}
We use the masses in Eq.~\eqref{eq:inputs} and set $\alpha=1/137$
as in Ref.~\cite{Zhang:2026jcy}. We evolve the strong coupling
at one loop using \texttt{RunDec}~\cite{Chetyrkin:2000yt} and
obtain $\alpha_s(M)=0.192$.
We take the decay LDME for the $J/\psi$ from
Ref.~\cite{Bodwin:2007fz} and multiply it by three to
include the polarization sum. The $\Upsilon$ production LDME
in Ref.~\cite{Li:2019anc} already includes this sum.
Heavy quark spin symmetry then gives
\begin{equation}
 \langle{\cal O}_{J/\psi}\rangle=3\langle{\cal O}_{\eta_c}\rangle
 =1.320~\GeV^3,\qquad
 \langle{\cal O}_{\Upsilon}\rangle=3\langle{\cal O}_{\eta_b}\rangle
 =9.280~\GeV^3.
 \label{eq:Hvalues}
\end{equation}

For Model~I, the authors of Ref.~\cite{Feng:2026lmr} obtained the
wave functions at the origin by solving the four-body Schr\"odinger
equation with the potential of Yang, Ping and Segovia~\cite{Yang:2021hrb}.
For Model~II, they used the wave functions at the origin
provided by the authors of Ref.~\cite{Wang:2026gch}. We take the
production LDMEs for both models from Table~I of Ref.~\cite{Feng:2026lmr}.
In each model, the physical state label $n$ runs from I to IV
for $\Tbc^{0^{++}}$ and $\Tbc^{1^{+-}}$, and from I to II for
$\Tbc^{1^{++}}$ and $\Tbc^{2^{++}}$.
The indices $a,b$ label the spin and color configurations of each state.

The production LDMEs are summed over
polarizations and are given in the $(b\bar b)(c\bar c)$ basis.
At leading order in the velocity expansion we use vacuum
saturation to relate them to the wave functions in
Eq.~\eqref{eq:current}. Denoting the components at the origin
in that basis by $\psi_i$, we have
\begin{equation}
 \langle{\cal O}_{ij}^{\mathrm{prod}}\rangle
 \simeq (2J+1)\psi_i\psi_j,\qquad
 L_{na}=4\sum_i (\mathbf{R}\otimes \mathbf{U})_{ia}\,\psi_i .
 \label{eq:rotate}
\end{equation}
The two color
configurations are ordered as singlet and octet. For each
color the spin order is $[00],[11]$ for
$\Tbc^{0^{++}}$, $[01],[10]$ for $\Tbc^{1^{+-}}$, and
$[11]$ for $\Tbc^{1^{++}}$ and $\Tbc^{2^{++}}$.
The two entries in brackets refer to the $b\bar b$ and
$c\bar c$ spins. With the phases of Sec.~\ref{sec:framework},
the transformations are
\begin{equation}
 \mathbf{R}=\frac1{\sqrt3}\begin{pmatrix}1&\sqrt2\\ \sqrt2&-1\end{pmatrix},
 \, \mathbf{U}_{0^{++}}=\frac12\begin{pmatrix}1&-\sqrt3\\ \sqrt3&1\end{pmatrix},
 \, \mathbf{U}_{1^{+-}}=\frac1{\sqrt2}\begin{pmatrix}-1&1\\1&1\end{pmatrix},
 \, \mathbf{U}_{1^{++}}=\mathbf{U}_{2^{++}}=1 .
 \label{eq:rotation}
\end{equation}
We obtained these matrices by contracting the color and spin
tensors of Eqs.~(4) and (5) of Ref.~\cite{Feng:2026lmr} with our
basis tensors. The color matrix agrees with Eq.~(A4) of that reference.
For $J^{PC}=0^{++}$ and $1^{+-}$, our phase convention reverses the
sign of the second column of the spin matrices in Eq.~(A5) of
Ref.~\cite{Feng:2026lmr}.
An overall phase of a state is immaterial. Equation~\eqref{eq:rotate}
removes the production polarization sum before the decay width
is evaluated. Since both transformations are orthogonal, we have
\[ \sum_a L_{na}^2=\frac{16}{2J+1}
 \sum_i\langle{\cal O}^{\mathrm{prod}}_{ii}\rangle . \]

The entries in Table~I of Ref.~\cite{Feng:2026lmr} are in units of
$10^{-3}\,\GeV^9$. The corresponding decay matrix elements are
listed in Table~\ref{tab:ldmes}.

\clearpage

\begin{table}[!ht]
\centering
\caption{Four quark decay matrix elements $L_{na}$ in units of
$10^{-3}\,\GeV^{9/2}$ inferred from Table~I of Ref.~\cite{Feng:2026lmr}.
Each row gives the components of one mass eigenstate $n$ in the
basis of Table~\ref{tab:basis}. We choose the largest component in
magnitude to be positive. A dash indicates an absent configuration.}
\label{tab:ldmes}
\def\baselinestretch{1.0}\small\setlength{\tabcolsep}{7pt}\renewcommand{\arraystretch}{1.20}
\begin{tabular*}{\linewidth}{@{\extracolsep{\fill}\hspace{20pt}}cccrrrr@{}}
\toprule
Model & Parent & State~$n$ & $L_{n1}$ & $L_{n2}$ & $L_{n3}$ & $L_{n4}$ \\
\midrule
\multirow[c]{12}{*}[0.62pt]{Model I} & \multirow[c]{4}{*}{$\Tbc^{0^{++}}$} & I & $86.696$ & $86.468$ & $-55.512$ & $-47.290$ \\
 &  & II & $-90.410$ & $82.496$ & $-64.843$ & $167.892$ \\
 &  & III & $63.861$ & $0.315$ & $82.001$ & $68.533$ \\
 &  & IV & $-47.690$ & $65.489$ & $33.458$ & $-32.765$ \\
\cline{2-7}
 & \multirow[c]{2}{*}{$\Tbc^{1^{++}}$} & I & $103.670$ & $-68.504$ & --- & --- \\
 &  & II & $63.900$ & $97.270$ & --- & --- \\
\cline{2-7}
 & \multirow[c]{4}{*}{$\Tbc^{1^{+-}}$} & I & $-9.901$ & $95.719$ & $6.023$ & $-57.905$ \\
 &  & II & $80.707$ & $6.637$ & $-51.106$ & $-5.658$ \\
 &  & III & $84.512$ & $63.002$ & $99.024$ & $118.465$ \\
 &  & IV & $-63.821$ & $39.264$ & $-73.597$ & $84.328$ \\
\cline{2-7}
 & \multirow[c]{2}{*}{$\Tbc^{2^{++}}$} & I & $80.851$ & $-51.357$ & --- & --- \\
 &  & II & $64.878$ & $96.785$ & --- & --- \\
\midrule
\multirow[c]{12}{*}[0.62pt]{Model II} & \multirow[c]{4}{*}{$\Tbc^{0^{++}}$} & I & $-77.518$ & $-93.033$ & $69.144$ & $224.069$ \\
 &  & II & $-93.622$ & $7.219$ & $161.193$ & $-128.066$ \\
 &  & III & $122.283$ & $177.479$ & $75.599$ & $94.687$ \\
 &  & IV & $194.166$ & $-144.681$ & $57.394$ & $-33.184$ \\
\cline{2-7}
 & \multirow[c]{2}{*}{$\Tbc^{1^{++}}$} & I & $-68.777$ & $192.844$ & --- & --- \\
 &  & II & $227.726$ & $58.237$ & --- & --- \\
\cline{2-7}
 & \multirow[c]{4}{*}{$\Tbc^{1^{+-}}$} & I & $203.317$ & $-32.548$ & $-112.092$ & $19.455$ \\
 &  & II & $36.384$ & $212.472$ & $-12.703$ & $-95.304$ \\
 &  & III & $85.591$ & $63.496$ & $126.058$ & $164.924$ \\
 &  & IV & $-97.094$ & $70.035$ & $-129.380$ & $151.506$ \\
\cline{2-7}
 & \multirow[c]{2}{*}{$\Tbc^{2^{++}}$} & I & $-88.651$ & $172.300$ & --- & --- \\
 &  & II & $192.132$ & $79.478$ & --- & --- \\
\bottomrule
\end{tabular*}
\end{table}

It is instructive to compare the two $\Tbc^{2^{++}}$ states in
Table~\ref{tab:ldmes}. In both models the antitriplet and sextet
components have opposite signs for state~I and the same sign for
state~II. Since the interference coefficient at LO is negative
for both $J/\psi+\gamma$ and $\Upsilon+\gamma$, the interference
enhances both decay widths of state~I and suppresses those of
state~II. The relative magnitudes of the two components, however,
differ appreciably between the models. For state~I the antitriplet
component is larger in Model~I, whereas the sextet component is
larger in Model~II.

\clearpage
We present our predictions for the decay widths and branching
fractions in Tables~\ref{tab:c1}--\ref{tab:b2}. We take $m_T=2M$
and $m_H=2m_Q$ at leading order in the velocity expansion.
For a given $J^{PC}$ and final state, the differences among the
decay widths of the mass eigenstates thus arise from the matrix
elements in Table~\ref{tab:ldmes}. We group the diagonal
terms by the color of the $bc$ pair. The interference column
includes all pairs of distinct configurations, even those
with the same color and different spins. The NLO widths
include the LO contributions. We take $\mu_R=M$ for the central values
and estimate the upper and lower uncertainties by varying $\mu_R$
from $M/2$ to $2M$.

The branching fractions are given by
\begin{equation}
 \mathrm{Br}[\Tbc^{J^{PC}}(n)\to H+\gamma]=
 \frac{\Gamma[\Tbc^{J^{PC}}(n)\to H+\gamma]}
 {\Gamma_{\rm tot}[\Tbc^{J^{PC}}(n)]}.
 \label{eq:branch}
\end{equation}
We adopt $\Gamma_{\rm tot}[\Tbc^{J^{PC}}(n)]\simeq 0.117~\GeV$
as a common reference width for all the states~\cite{Agaev:2024qbh}.

A striking feature of Tables~\ref{tab:c1}--\ref{tab:b2} is the
large difference between the widths for decays into charmonium
and bottomonium. For instance, the photon momentum in
$\Tbc^{0^{++}}\to\Upsilon+\gamma$ is only about $44\%$ of that in
$\Tbc^{0^{++}}\to J/\psi+\gamma$. The larger LDME for the
$\Upsilon$ more than compensates for this phase space suppression.
Together, phase space and the quarkonium LDME enhance the
$\Upsilon+\gamma$ width by a factor of only $3.1$. The much larger enhancement
in the tables originates mainly from the SDCs. For the same
spin and color configuration, the scalar diagonal coefficients
at LO in Table~\ref{tab:bottom} exceed those in Table~\ref{tab:charm}
by factors ranging from $6.6\times10^3$ to $7.8\times10^3$.

The sign and magnitude of the interference are particularly
important for the scalar states. In these decays there is only
one independent helicity amplitude. Consequently, contributions
from different configurations can nearly cancel even when the
individual diagonal terms are large. This also makes the
relative size of the QCD correction sensitive to the choice of
the four quark matrix elements.

At LO, all decay widths are
proportional to $\alpha_s^4(\mu_R)$ and vary from $+103\%$ to
$-45\%$ relative to their central values as $\mu_R$ increases
from $M/2$ to $2M$. Of the 48 NLO decay widths in the two
models, 38 remain positive. After normalizing the LO
and NLO widths to their respective central values, we find that
the NLO corrections reduce the renormalization scale dependence
in 35 of these 38 cases. The three exceptions occur in
$\Tbc^{0^{++}}\to\Upsilon+\gamma$ and
$\Tbc^{1^{+-}}\to\eta_c+\gamma$. In all three, destructive interference
cancels more than $96\%$ of the sum of the diagonal terms at LO.
The same cancellation suppresses the coefficient of the logarithm
in Eq.~\eqref{eq:scale}. The renormalization scale dependence then comes mainly
from the factor $\alpha_s^5(\mu_R)$ in the finite correction.

\clearpage
\begin{table}[!ht]
\centering
\caption{Decay widths in eV and branching fractions for radiative decays
into charmonium in Model~I. The errors are due to the variation of
$\mu_R$. A dash denotes a decay for which the NLO width becomes
nonpositive.}
\label{tab:c1}
\def\baselinestretch{1.0}\small\setlength{\tabcolsep}{3.75pt}\renewcommand{\arraystretch}{1.33}
\resizebox{\linewidth}{!}{\begin{tabular}{cccccccc}
\toprule
Channel & State~$n$ & Order & $\sixc\otimes\bar{\sixc}$ & $\atc\otimes\mathbf{3}$ & Interference & Total & $\mathrm{Br}$ \\
\midrule
\multirow[c]{8}{*}[0.64pt]{$\Tbc^{0^{++}}\to J/\psi+\gamma$} & \multirow{2}{*}{I} & LO & $0.062^{+0.064}_{-0.028}$ & $0.469^{+0.482}_{-0.212}$ & $-0.471^{+0.213}_{-0.484}$ & $0.060^{+0.062}_{-0.027}$ & $5.118\times10^{-10}$ \\
 &  & NLO & $0.142^{+0.080}_{-0.051}$ & $1.007^{+0.511}_{-0.353}$ & $-1.000^{+0.348}_{-0.497}$ & $0.149^{+0.094}_{-0.056}$ & $1.271\times10^{-9}$ \\
\cline{2-8}
 & \multirow{2}{*}{II} & LO & $0.630^{+0.648}_{-0.284}$ & $0.456^{+0.469}_{-0.206}$ & $-1.085^{+0.490}_{-1.116}$ & $0.001^{+0.001}_{-0.0004}$ & $9.097\times10^{-12}$ \\
 &  & NLO & $1.489^{+0.881}_{-0.546}$ & $0.980^{+0.497}_{-0.343}$ & $-2.472^{+0.890}_{-1.383}$ & $-0.003^{+0.002}_{-0.006}$ & --- \\
\cline{2-8}
 & \multirow{2}{*}{III} & LO & $0.131^{+0.135}_{-0.059}$ & $0.091^{+0.093}_{-0.041}$ & $-0.023^{+0.010}_{-0.023}$ & $0.199^{+0.205}_{-0.090}$ & $1.696\times10^{-9}$ \\
 &  & NLO & $0.300^{+0.169}_{-0.108}$ & $0.193^{+0.096}_{-0.067}$ & $-0.022^{+0.013}_{-0.00001}$ & $0.471^{+0.279}_{-0.173}$ & $4.013\times10^{-9}$ \\
\cline{2-8}
 & \multirow{2}{*}{IV} & LO & $0.028^{+0.029}_{-0.013}$ & $0.224^{+0.230}_{-0.101}$ & $0.494^{+0.508}_{-0.223}$ & $0.746^{+0.767}_{-0.337}$ & $6.354\times10^{-9}$ \\
 &  & NLO & $0.065^{+0.037}_{-0.024}$ & $0.481^{+0.245}_{-0.169}$ & $1.075^{+0.559}_{-0.379}$ & $1.622^{+0.841}_{-0.571}$ & $1.381\times10^{-8}$ \\
\midrule
\multirow[c]{4}{*}[0.64pt]{$\Tbc^{1^{++}}\to J/\psi+\gamma$} & \multirow{2}{*}{I} & LO & $0.019^{+0.020}_{-0.009}$ & $0.058^{+0.060}_{-0.026}$ & $0.067^{+0.069}_{-0.030}$ & $0.144^{+0.148}_{-0.065}$ & $1.228\times10^{-9}$ \\
 &  & NLO & $0.032^{+0.007}_{-0.009}$ & $0.120^{+0.057}_{-0.041}$ & $0.125^{+0.046}_{-0.040}$ & $0.277^{+0.111}_{-0.091}$ & $2.358\times10^{-9}$ \\
\cline{2-8}
 & \multirow{2}{*}{II} & LO & $0.039^{+0.040}_{-0.018}$ & $0.022^{+0.023}_{-0.010}$ & $-0.058^{+0.026}_{-0.060}$ & $0.003^{+0.003}_{-0.001}$ & $2.514\times10^{-11}$ \\
 &  & NLO & $0.065^{+0.015}_{-0.019}$ & $0.046^{+0.022}_{-0.016}$ & $-0.109^{+0.035}_{-0.041}$ & $0.001^{+0.001}_{-0.004}$ & --- \\
\midrule
\multirow[c]{8}{*}[0.64pt]{$\Tbc^{1^{+-}}\to \eta_c+\gamma$} & \multirow{2}{*}{I} & LO & $0.001^{+0.001}_{-0.0003}$ & $0.005^{+0.005}_{-0.002}$ & $-0.006^{+0.003}_{-0.006}$ & $0.0001^{+0.0001}_{-0.00006}$ & $1.155\times10^{-12}$ \\
 &  & NLO & $0.00006^{+0.0002}_{-0.001}$ & $0.006^{+0.00001}_{-0.002}$ & $-0.002^{+0.009}_{-0.001}$ & $0.004^{+0.005}_{-0.002}$ & $3.034\times10^{-11}$ \\
\cline{2-8}
 & \multirow{2}{*}{II} & LO & $0.018^{+0.019}_{-0.008}$ & $0.234^{+0.241}_{-0.106}$ & $0.138^{+0.142}_{-0.062}$ & $0.391^{+0.402}_{-0.176}$ & $3.327\times10^{-9}$ \\
 &  & NLO & $0.056^{+0.044}_{-0.023}$ & $0.582^{+0.367}_{-0.218}$ & $0.367^{+0.251}_{-0.141}$ & $1.005^{+0.662}_{-0.381}$ & $8.560\times10^{-9}$ \\
\cline{2-8}
 & \multirow{2}{*}{III} & LO & $0.071^{+0.073}_{-0.032}$ & $0.258^{+0.265}_{-0.116}$ & $-0.278^{+0.126}_{-0.286}$ & $0.051^{+0.052}_{-0.023}$ & $4.338\times10^{-10}$ \\
 &  & NLO & $0.208^{+0.156}_{-0.083}$ & $0.637^{+0.399}_{-0.238}$ & $-0.739^{+0.284}_{-0.504}$ & $0.106^{+0.051}_{-0.037}$ & $9.045\times10^{-10}$ \\
\cline{2-8}
 & \multirow{2}{*}{IV} & LO & $0.039^{+0.040}_{-0.018}$ & $0.147^{+0.151}_{-0.066}$ & $-0.145^{+0.065}_{-0.149}$ & $0.041^{+0.042}_{-0.019}$ & $3.507\times10^{-10}$ \\
 &  & NLO & $0.115^{+0.087}_{-0.046}$ & $0.363^{+0.228}_{-0.136}$ & $-0.410^{+0.161}_{-0.298}$ & $0.069^{+0.017}_{-0.021}$ & $5.860\times10^{-10}$ \\
\midrule
\multirow[c]{4}{*}[0.64pt]{$\Tbc^{2^{++}}\to J/\psi+\gamma$} & \multirow{2}{*}{I} & LO & $0.045^{+0.046}_{-0.020}$ & $0.187^{+0.192}_{-0.084}$ & $0.178^{+0.183}_{-0.080}$ & $0.410^{+0.421}_{-0.185}$ & $3.489\times10^{-9}$ \\
 &  & NLO & $0.076^{+0.020}_{-0.023}$ & $0.344^{+0.123}_{-0.110}$ & $0.318^{+0.103}_{-0.100}$ & $0.738^{+0.245}_{-0.233}$ & $6.287\times10^{-9}$ \\
\cline{2-8}
 & \multirow{2}{*}{II} & LO & $0.159^{+0.164}_{-0.072}$ & $0.120^{+0.124}_{-0.054}$ & $-0.269^{+0.122}_{-0.277}$ & $0.010^{+0.010}_{-0.005}$ & $8.619\times10^{-11}$ \\
 &  & NLO & $0.269^{+0.070}_{-0.081}$ & $0.222^{+0.079}_{-0.071}$ & $-0.481^{+0.151}_{-0.155}$ & $0.010^{+0.00001}_{-0.006}$ & $8.222\times10^{-11}$ \\
\bottomrule
\end{tabular}}
\end{table}

Table~\ref{tab:c1} shows that the QCD corrections at $\mu_R=M$
enhance the diagonal terms in both color channels for all eight
$J/\psi+\gamma$ widths in Model~I. The corrections to the widths
are nevertheless negative for the states labeled II in the
$0^{++}$, $1^{++}$ and $2^{++}$ sectors. In all three decays,
destructive interference cancels more than $95\%$ of the sum of
the diagonal terms at LO. The NLO correction to the interference
more than offsets the increase in the diagonal terms.

\clearpage
\begin{table}[!ht]
\centering
\caption{Decay widths in keV and branching fractions for radiative decays
into bottomonium in Model~I. The notation is the same as in Table~\ref{tab:c1}.}
\label{tab:b1}
\def\baselinestretch{1.0}\small\setlength{\tabcolsep}{3.75pt}\renewcommand{\arraystretch}{1.33}
\resizebox{\linewidth}{!}{\begin{tabular}{cccccccc}
\toprule
Channel & State~$n$ & Order & $\sixc\otimes\bar{\sixc}$ & $\atc\otimes\mathbf{3}$ & Interference & Total & $\mathrm{Br}$ \\
\midrule
\multirow[c]{8}{*}[0.64pt]{$\Tbc^{0^{++}}\to \Upsilon+\gamma$} & \multirow{2}{*}{I} & LO & $1.464^{+1.505}_{-0.661}$ & $9.471^{+9.741}_{-4.277}$ & $-9.586^{+4.329}_{-9.858}$ & $1.349^{+1.387}_{-0.609}$ & $1.149\times10^{-5}$ \\
 &  & NLO & $3.440^{+2.017}_{-1.257}$ & $19.742^{+9.470}_{-6.804}$ & $-17.968^{+5.823}_{-6.724}$ & $5.214^{+4.762}_{-2.238}$ & $4.441\times10^{-5}$ \\
\cline{2-8}
 & \multirow{2}{*}{II} & LO & $15.026^{+15.453}_{-6.786}$ & $9.218^{+9.480}_{-4.163}$ & $-24.205^{+10.932}_{-24.893}$ & $0.038^{+0.040}_{-0.017}$ & $3.278\times10^{-7}$ \\
 &  & NLO & $33.589^{+18.247}_{-11.993}$ & $18.775^{+8.593}_{-6.390}$ & $-51.997^{+18.204}_{-26.395}$ & $0.366^{+0.445}_{-0.179}$ & $3.120\times10^{-6}$ \\
\cline{2-8}
 & \multirow{2}{*}{III} & LO & $3.099^{+3.187}_{-1.399}$ & $1.826^{+1.878}_{-0.825}$ & $-0.566^{+0.256}_{-0.582}$ & $4.358^{+4.482}_{-1.968}$ & $3.712\times10^{-5}$ \\
 &  & NLO & $7.296^{+4.287}_{-2.668}$ & $2.464^{+0.168}_{-0.603}$ & $-3.635^{+1.703}_{-4.054}$ & $6.124^{+0.557}_{-1.568}$ & $5.217\times10^{-5}$ \\
\cline{2-8}
 & \multirow{2}{*}{IV} & LO & $0.667^{+0.686}_{-0.301}$ & $4.521^{+4.649}_{-2.042}$ & $10.486^{+10.785}_{-4.736}$ & $15.674^{+16.120}_{-7.079}$ & $1.335\times10^{-4}$ \\
 &  & NLO & $1.550^{+0.894}_{-0.563}$ & $10.094^{+5.473}_{-3.602}$ & $22.503^{+11.401}_{-7.874}$ & $34.146^{+17.767}_{-12.039}$ & $2.909\times10^{-4}$ \\
\midrule
\multirow[c]{4}{*}[0.64pt]{$\Tbc^{1^{++}}\to \Upsilon+\gamma$} & \multirow{2}{*}{I} & LO & $0.047^{+0.048}_{-0.021}$ & $0.288^{+0.296}_{-0.130}$ & $0.154^{+0.158}_{-0.069}$ & $0.488^{+0.502}_{-0.220}$ & $4.157\times10^{-6}$ \\
 &  & NLO & $0.024^{+0.006}_{-0.058}$ & $-0.229^{+0.231}_{-0.889}$ & $0.213^{+0.017}_{-0.054}$ & $0.008^{+0.183}_{-0.946}$ & --- \\
\cline{2-8}
 & \multirow{2}{*}{II} & LO & $0.094^{+0.097}_{-0.043}$ & $0.109^{+0.112}_{-0.049}$ & $-0.134^{+0.061}_{-0.138}$ & $0.069^{+0.071}_{-0.031}$ & $5.875\times10^{-7}$ \\
 &  & NLO & $0.048^{+0.011}_{-0.117}$ & $-0.087^{+0.088}_{-0.338}$ & $-0.186^{+0.047}_{-0.015}$ & $-0.225^{+0.145}_{-0.456}$ & --- \\
\midrule
\multirow[c]{8}{*}[0.64pt]{$\Tbc^{1^{+-}}\to \eta_b+\gamma$} & \multirow{2}{*}{I} & LO & $0.192^{+0.197}_{-0.087}$ & $0.962^{+0.990}_{-0.435}$ & $0.137^{+0.141}_{-0.062}$ & $1.291^{+1.327}_{-0.583}$ & $1.099\times10^{-5}$ \\
 &  & NLO & $0.424^{+0.226}_{-0.151}$ & $3.113^{+2.535}_{-1.276}$ & $0.553^{+0.518}_{-0.240}$ & $4.090^{+3.279}_{-1.666}$ & $3.484\times10^{-5}$ \\
\cline{2-8}
 & \multirow{2}{*}{II} & LO & $0.409^{+0.420}_{-0.184}$ & $2.251^{+2.315}_{-1.016}$ & $2.383^{+2.451}_{-1.076}$ & $5.042^{+5.185}_{-2.277}$ & $4.295\times10^{-5}$ \\
 &  & NLO & $1.073^{+0.723}_{-0.411}$ & $3.924^{+1.161}_{-1.212}$ & $5.326^{+2.893}_{-1.902}$ & $10.324^{+4.777}_{-3.524}$ & $8.794\times10^{-5}$ \\
\cline{2-8}
 & \multirow{2}{*}{III} & LO & $2.307^{+2.372}_{-1.042}$ & $2.865^{+2.947}_{-1.294}$ & $-5.165^{+2.333}_{-5.312}$ & $0.007^{+0.007}_{-0.003}$ & $6.119\times10^{-8}$ \\
 &  & NLO & $5.728^{+3.613}_{-2.143}$ & $5.610^{+2.350}_{-1.867}$ & $-11.369^{+4.029}_{-6.022}$ & $-0.031^{+0.019}_{-0.059}$ & --- \\
\cline{2-8}
 & \multirow{2}{*}{IV} & LO & $1.239^{+1.274}_{-0.559}$ & $1.561^{+1.605}_{-0.705}$ & $-2.549^{+1.151}_{-2.622}$ & $0.250^{+0.257}_{-0.113}$ & $2.130\times10^{-6}$ \\
 &  & NLO & $3.086^{+1.954}_{-1.156}$ & $2.959^{+1.142}_{-0.966}$ & $-6.179^{+2.289}_{-3.779}$ & $-0.135^{+0.167}_{-0.683}$ & --- \\
\midrule
\multirow[c]{4}{*}[0.64pt]{$\Tbc^{2^{++}}\to \Upsilon+\gamma$} & \multirow{2}{*}{I} & LO & $0.151^{+0.156}_{-0.068}$ & $0.295^{+0.304}_{-0.133}$ & $0.383^{+0.393}_{-0.173}$ & $0.829^{+0.853}_{-0.375}$ & $7.064\times10^{-6}$ \\
 &  & NLO & $0.246^{+0.052}_{-0.072}$ & $0.134^{+0.043}_{-0.389}$ & $0.520^{+0.038}_{-0.129}$ & $0.900^{+0.004}_{-0.347}$ & $7.670\times10^{-6}$ \\
\cline{2-8}
 & \multirow{2}{*}{II} & LO & $0.537^{+0.552}_{-0.243}$ & $0.190^{+0.196}_{-0.086}$ & $-0.579^{+0.261}_{-0.595}$ & $0.149^{+0.153}_{-0.067}$ & $1.268\times10^{-6}$ \\
 &  & NLO & $0.872^{+0.186}_{-0.255}$ & $0.087^{+0.028}_{-0.250}$ & $-0.787^{+0.194}_{-0.057}$ & $0.172^{+0.002}_{-0.048}$ & $1.465\times10^{-6}$ \\
\bottomrule
\end{tabular}}
\end{table}

For the scalar states, the suppression of the $J/\psi+\gamma$
and $\Upsilon+\gamma$ widths is closely correlated. In Model~I,
state~II has the largest sum of diagonal terms at LO in both
channels, yet it has the smallest width in each once interference
is included (Tables~\ref{tab:c1} and~\ref{tab:b1}). The same
reversal occurs for state~III in Model~II
(Tables~\ref{tab:c2} and~\ref{tab:b2}). This correlation can be
understood from Tables~\ref{tab:charm} and~\ref{tab:bottom}.
The four configurations enter the two LO amplitudes with the
same relative signs and nearly the same weights.

\clearpage
\begin{table}[!ht]
\centering
\caption{Decay widths in eV and branching fractions for radiative decays
into charmonium in Model~II. The notation is the same as in Table~\ref{tab:c1}.}
\label{tab:c2}
\def\baselinestretch{1.0}\small\setlength{\tabcolsep}{3.75pt}\renewcommand{\arraystretch}{1.29}
\resizebox{\linewidth}{!}{\begin{tabular}{cccccccc}
\toprule
Channel & State~$n$ & Order & $\sixc\otimes\bar{\sixc}$ & $\atc\otimes\mathbf{3}$ & Interference & Total & $\mathrm{Br}$ \\
\midrule
\multirow[c]{8}{*}[0.64pt]{$\Tbc^{0^{++}}\to J/\psi+\gamma$} & \multirow{2}{*}{I} & LO & $1.110^{+1.141}_{-0.501}$ & $0.483^{+0.497}_{-0.218}$ & $-0.328^{+0.148}_{-0.337}$ & $1.265^{+1.301}_{-0.571}$ & $1.078\times10^{-8}$ \\
 &  & NLO & $2.629^{+1.558}_{-0.964}$ & $1.039^{+0.528}_{-0.364}$ & $-0.641^{+0.213}_{-0.267}$ & $3.027^{+1.819}_{-1.115}$ & $2.578\times10^{-8}$ \\
\cline{2-8}
 & \multirow{2}{*}{II} & LO & $0.470^{+0.483}_{-0.212}$ & $0.197^{+0.202}_{-0.089}$ & $1.353^{+1.392}_{-0.611}$ & $2.019^{+2.077}_{-0.912}$ & $1.720\times10^{-8}$ \\
 &  & NLO & $1.071^{+0.600}_{-0.386}$ & $0.419^{+0.210}_{-0.146}$ & $2.949^{+1.535}_{-1.040}$ & $4.438^{+2.345}_{-1.572}$ & $3.781\times10^{-8}$ \\
\cline{2-8}
 & \multirow{2}{*}{III} & LO & $0.220^{+0.226}_{-0.099}$ & $1.605^{+1.650}_{-0.725}$ & $-1.752^{+0.791}_{-1.801}$ & $0.073^{+0.075}_{-0.033}$ & $6.184\times10^{-10}$ \\
 &  & NLO & $0.512^{+0.296}_{-0.186}$ & $3.452^{+1.757}_{-1.210}$ & $-3.837^{+1.357}_{-2.016}$ & $0.127^{+0.038}_{-0.039}$ & $1.080\times10^{-9}$ \\
\cline{2-8}
 & \multirow{2}{*}{IV} & LO & $0.038^{+0.039}_{-0.017}$ & $1.683^{+1.731}_{-0.760}$ & $0.712^{+0.732}_{-0.321}$ & $2.433^{+2.502}_{-1.099}$ & $2.072\times10^{-8}$ \\
 &  & NLO & $0.085^{+0.046}_{-0.030}$ & $3.607^{+1.824}_{-1.262}$ & $1.498^{+0.732}_{-0.519}$ & $5.191^{+2.602}_{-1.811}$ & $4.421\times10^{-8}$ \\
\midrule
\multirow[c]{4}{*}[0.64pt]{$\Tbc^{1^{++}}\to J/\psi+\gamma$} & \multirow{2}{*}{I} & LO & $0.154^{+0.159}_{-0.070}$ & $0.026^{+0.026}_{-0.012}$ & $0.125^{+0.128}_{-0.056}$ & $0.304^{+0.313}_{-0.137}$ & $2.593\times10^{-9}$ \\
 &  & NLO & $0.254^{+0.058}_{-0.075}$ & $0.053^{+0.025}_{-0.018}$ & $0.233^{+0.086}_{-0.075}$ & $0.539^{+0.169}_{-0.168}$ & $4.594\times10^{-9}$ \\
\cline{2-8}
 & \multirow{2}{*}{II} & LO & $0.014^{+0.014}_{-0.006}$ & $0.280^{+0.288}_{-0.126}$ & $-0.124^{+0.056}_{-0.128}$ & $0.169^{+0.174}_{-0.076}$ & $1.442\times10^{-9}$ \\
 &  & NLO & $0.023^{+0.005}_{-0.007}$ & $0.580^{+0.275}_{-0.199}$ & $-0.233^{+0.075}_{-0.086}$ & $0.370^{+0.194}_{-0.131}$ & $3.154\times10^{-9}$ \\
\midrule
\multirow[c]{8}{*}[0.64pt]{$\Tbc^{1^{+-}}\to \eta_c+\gamma$} & \multirow{2}{*}{I} & LO & $0.089^{+0.091}_{-0.040}$ & $1.488^{+1.530}_{-0.672}$ & $0.661^{+0.680}_{-0.299}$ & $2.238^{+2.301}_{-1.011}$ & $1.906\times10^{-8}$ \\
 &  & NLO & $0.270^{+0.210}_{-0.109}$ & $3.694^{+2.329}_{-1.382}$ & $1.981^{+1.518}_{-0.794}$ & $5.945^{+4.057}_{-2.284}$ & $5.064\times10^{-8}$ \\
\cline{2-8}
 & \multirow{2}{*}{II} & LO & $0.002^{+0.003}_{-0.001}$ & $0.056^{+0.058}_{-0.025}$ & $0.086^{+0.089}_{-0.039}$ & $0.145^{+0.149}_{-0.065}$ & $1.235\times10^{-9}$ \\
 &  & NLO & $0.002^{+0.0001}_{-0.003}$ & $0.102^{+0.035}_{-0.033}$ & $0.056^{+0.006}_{-0.090}$ & $0.160^{+0.001}_{-0.057}$ & $1.362\times10^{-9}$ \\
\cline{2-8}
 & \multirow{2}{*}{III} & LO & $0.116^{+0.119}_{-0.052}$ & $0.264^{+0.272}_{-0.119}$ & $-0.360^{+0.163}_{-0.370}$ & $0.020^{+0.021}_{-0.009}$ & $1.734\times10^{-10}$ \\
 &  & NLO & $0.336^{+0.250}_{-0.133}$ & $0.653^{+0.409}_{-0.244}$ & $-0.948^{+0.363}_{-0.640}$ & $0.042^{+0.019}_{-0.014}$ & $3.557\times10^{-10}$ \\
\cline{2-8}
 & \multirow{2}{*}{IV} & LO & $0.121^{+0.125}_{-0.055}$ & $0.340^{+0.350}_{-0.154}$ & $-0.390^{+0.176}_{-0.402}$ & $0.071^{+0.073}_{-0.032}$ & $6.069\times10^{-10}$ \\
 &  & NLO & $0.356^{+0.267}_{-0.141}$ & $0.841^{+0.527}_{-0.314}$ & $-1.097^{+0.430}_{-0.793}$ & $0.099^{+0.008}_{-0.025}$ & $8.415\times10^{-10}$ \\
\midrule
\multirow[c]{4}{*}[0.64pt]{$\Tbc^{2^{++}}\to J/\psi+\gamma$} & \multirow{2}{*}{I} & LO & $0.504^{+0.518}_{-0.228}$ & $0.225^{+0.231}_{-0.101}$ & $0.655^{+0.673}_{-0.296}$ & $1.383^{+1.423}_{-0.625}$ & $1.178\times10^{-8}$ \\
 &  & NLO & $0.852^{+0.222}_{-0.257}$ & $0.414^{+0.148}_{-0.133}$ & $1.170^{+0.378}_{-0.367}$ & $2.436^{+0.747}_{-0.758}$ & $2.075\times10^{-8}$ \\
\cline{2-8}
 & \multirow{2}{*}{II} & LO & $0.107^{+0.110}_{-0.048}$ & $1.055^{+1.085}_{-0.476}$ & $-0.655^{+0.296}_{-0.673}$ & $0.507^{+0.522}_{-0.229}$ & $4.320\times10^{-9}$ \\
 &  & NLO & $0.181^{+0.047}_{-0.055}$ & $1.944^{+0.694}_{-0.624}$ & $-1.170^{+0.367}_{-0.378}$ & $0.956^{+0.363}_{-0.311}$ & $8.143\times10^{-9}$ \\
\bottomrule
\end{tabular}}
\end{table}

In Model~II the NLO corrections at $\mu_R=M$ enhance all
12 decay widths into charmonium (Table~\ref{tab:c2}). For
$\Tbc^{1^{+-}}\to\eta_c+\gamma$ this enhancement occurs for all
four states in both models. The corresponding $\eta_b+\gamma$
widths fall into two groups (Tables~\ref{tab:b1} and~\ref{tab:b2}).
For states~I and II, interference is constructive and all four
NLO widths remain positive.
For states~III and IV, destructive interference cancels more than
$90\%$ of the diagonal contributions at LO. Only one of the four
NLO widths in this group stays positive.

\clearpage
\begin{table}[!ht]
\centering
\caption{Decay widths in keV and branching fractions for radiative decays
into bottomonium in Model~II. The notation is the same as in Table~\ref{tab:c1}.}
\label{tab:b2}
\def\baselinestretch{1.0}\small\setlength{\tabcolsep}{3.75pt}\renewcommand{\arraystretch}{1.33}
\resizebox{\linewidth}{!}{\begin{tabular}{cccccccc}
\toprule
Channel & State~$n$ & Order & $\sixc\otimes\bar{\sixc}$ & $\atc\otimes\mathbf{3}$ & Interference & Total & $\mathrm{Br}$ \\
\midrule
\multirow[c]{8}{*}[0.64pt]{$\Tbc^{0^{++}}\to \Upsilon+\gamma$} & \multirow{2}{*}{I} & LO & $26.496^{+27.249}_{-11.966}$ & $9.759^{+10.036}_{-4.407}$ & $-6.743^{+3.045}_{-6.934}$ & $29.512^{+30.351}_{-13.328}$ & $2.514\times10^{-4}$ \\
 &  & NLO & $59.063^{+31.940}_{-21.060}$ & $21.228^{+11.016}_{-7.479}$ & $-5.555^{+5.334}_{-0.120}$ & $74.736^{+48.290}_{-28.183}$ & $6.366\times10^{-4}$ \\
\cline{2-8}
 & \multirow{2}{*}{II} & LO & $11.067^{+11.382}_{-4.998}$ & $3.967^{+4.080}_{-1.792}$ & $29.922^{+30.773}_{-13.514}$ & $44.956^{+46.235}_{-20.303}$ & $3.829\times10^{-4}$ \\
 &  & NLO & $26.182^{+15.489}_{-9.595}$ & $5.401^{+0.393}_{-1.335}$ & $63.813^{+31.968}_{-22.258}$ & $95.396^{+47.349}_{-33.189}$ & $8.126\times10^{-4}$ \\
\cline{2-8}
 & \multirow{2}{*}{III} & LO & $5.212^{+5.360}_{-2.354}$ & $32.419^{+33.341}_{-14.641}$ & $-36.464^{+16.468}_{-37.501}$ & $1.166^{+1.199}_{-0.527}$ & $9.933\times10^{-6}$ \\
 &  & NLO & $11.918^{+6.710}_{-4.301}$ & $73.076^{+40.230}_{-26.195}$ & $-77.974^{+27.235}_{-39.253}$ & $7.020^{+7.687}_{-3.262}$ & $5.980\times10^{-5}$ \\
\cline{2-8}
 & \multirow{2}{*}{IV} & LO & $0.896^{+0.922}_{-0.405}$ & $33.975^{+34.941}_{-15.344}$ & $12.978^{+13.347}_{-5.861}$ & $47.849^{+49.210}_{-21.610}$ & $4.076\times10^{-4}$ \\
 &  & NLO & $2.195^{+1.361}_{-0.817}$ & $65.334^{+26.177}_{-21.511}$ & $19.160^{+2.391}_{-5.156}$ & $86.688^{+29.302}_{-27.483}$ & $7.384\times10^{-4}$ \\
\midrule
\multirow[c]{4}{*}[0.64pt]{$\Tbc^{1^{++}}\to \Upsilon+\gamma$} & \multirow{2}{*}{I} & LO & $0.370^{+0.381}_{-0.167}$ & $0.127^{+0.130}_{-0.057}$ & $0.287^{+0.295}_{-0.130}$ & $0.784^{+0.806}_{-0.354}$ & $6.676\times10^{-6}$ \\
 &  & NLO & $0.187^{+0.045}_{-0.460}$ & $-0.101^{+0.102}_{-0.391}$ & $0.397^{+0.033}_{-0.100}$ & $0.484^{+0.060}_{-0.850}$ & --- \\
\cline{2-8}
 & \multirow{2}{*}{II} & LO & $0.034^{+0.035}_{-0.015}$ & $1.388^{+1.428}_{-0.627}$ & $-0.287^{+0.130}_{-0.295}$ & $1.135^{+1.167}_{-0.513}$ & $9.667\times10^{-6}$ \\
 &  & NLO & $0.017^{+0.004}_{-0.042}$ & $-1.103^{+1.113}_{-4.290}$ & $-0.397^{+0.100}_{-0.033}$ & $-1.483^{+1.217}_{-4.334}$ & --- \\
\midrule
\multirow[c]{8}{*}[0.64pt]{$\Tbc^{1^{+-}}\to \eta_b+\gamma$} & \multirow{2}{*}{I} & LO & $1.978^{+2.034}_{-0.893}$ & $14.362^{+14.770}_{-6.486}$ & $5.766^{+5.930}_{-2.604}$ & $22.106^{+22.734}_{-9.984}$ & $1.883\times10^{-4}$ \\
 &  & NLO & $5.190^{+3.494}_{-1.985}$ & $25.165^{+7.581}_{-7.798}$ & $11.268^{+4.698}_{-3.746}$ & $41.623^{+15.773}_{-13.528}$ & $3.545\times10^{-4}$ \\
\cline{2-8}
 & \multirow{2}{*}{II} & LO & $0.530^{+0.545}_{-0.239}$ & $5.031^{+5.174}_{-2.272}$ & $8.006^{+8.234}_{-3.616}$ & $13.567^{+13.953}_{-6.127}$ & $1.156\times10^{-4}$ \\
 &  & NLO & $1.175^{+0.630}_{-0.418}$ & $15.841^{+12.638}_{-6.442}$ & $20.512^{+13.438}_{-7.771}$ & $37.528^{+26.706}_{-14.631}$ & $3.197\times10^{-4}$ \\
\cline{2-8}
 & \multirow{2}{*}{III} & LO & $3.986^{+4.099}_{-1.800}$ & $2.935^{+3.018}_{-1.325}$ & $-6.591^{+2.977}_{-6.779}$ & $0.329^{+0.339}_{-0.149}$ & $2.806\times10^{-6}$ \\
 &  & NLO & $9.826^{+6.142}_{-3.665}$ & $5.741^{+2.400}_{-1.910}$ & $-14.438^{+5.104}_{-7.583}$ & $1.129^{+0.958}_{-0.470}$ & $9.619\times10^{-6}$ \\
\cline{2-8}
 & \multirow{2}{*}{IV} & LO & $3.882^{+3.993}_{-1.753}$ & $3.748^{+3.854}_{-1.693}$ & $-7.254^{+3.276}_{-7.461}$ & $0.375^{+0.386}_{-0.170}$ & $3.198\times10^{-6}$ \\
 &  & NLO & $9.655^{+6.102}_{-3.614}$ & $7.293^{+3.010}_{-2.418}$ & $-17.526^{+6.482}_{-10.670}$ & $-0.578^{+0.449}_{-1.558}$ & --- \\
\midrule
\multirow[c]{4}{*}[0.64pt]{$\Tbc^{2^{++}}\to \Upsilon+\gamma$} & \multirow{2}{*}{I} & LO & $1.702^{+1.751}_{-0.769}$ & $0.355^{+0.365}_{-0.160}$ & $1.407^{+1.448}_{-0.636}$ & $3.465^{+3.564}_{-1.565}$ & $2.952\times10^{-5}$ \\
 &  & NLO & $2.765^{+0.590}_{-0.809}$ & $0.162^{+0.051}_{-0.467}$ & $1.914^{+0.138}_{-0.473}$ & $4.841^{+0.423}_{-1.231}$ & $4.123\times10^{-5}$ \\
\cline{2-8}
 & \multirow{2}{*}{II} & LO & $0.362^{+0.373}_{-0.164}$ & $1.669^{+1.716}_{-0.754}$ & $-1.407^{+0.635}_{-1.447}$ & $0.624^{+0.641}_{-0.282}$ & $5.312\times10^{-6}$ \\
 &  & NLO & $0.588^{+0.126}_{-0.172}$ & $0.759^{+0.242}_{-2.195}$ & $-1.914^{+0.473}_{-0.138}$ & $-0.566^{+0.538}_{-2.028}$ & --- \\
\bottomrule
\end{tabular}}
\end{table}

The $\Upsilon+\gamma$ widths of the axial vector and tensor
states show a marked difference at $\mu_R=M/2$
(Tables~\ref{tab:b1} and~\ref{tab:b2}). For
$\Tbc^{1^{++}}\to\Upsilon+\gamma$, both eigenvalues of the
NLO coefficient matrix $[c_{ab}(\mu_R)]$ are negative at this
scale, as follows from Eq.~\eqref{eq:scale} and
Table~\ref{tab:bottom}. Thus no choice of the weights
or signs of the two color components can give a positive NLO
width. For $\Tbc^{2^{++}}\to\Upsilon+\gamma$, the eigenvalues
have opposite signs, and the sign of the NLO width depends on
the color composition of the state.

\clearpage
Some of the NLO decay widths in Tables~\ref{tab:c1}--\ref{tab:b2}
are negative.
A physical decay width must be nonnegative, although the
interference between two configurations can have either sign.
In Eq.~\eqref{eq:nlo-matching} we retain the square of the tree
amplitude and its interference with the one loop amplitude.
If the latter contribution is negative and exceeds the former
in magnitude, the width truncated at order $\alpha\alpha_s^5$
is negative. In this situation a calculation through NLO is
insufficient to predict the decay width reliably at that scale.
Squaring the sum of the two amplitudes would
give a nonnegative decay width. However, the square of the one loop amplitude
is only part of the next-to-next-to-leading order (NNLO) correction at order $\alpha\alpha_s^6$.
The interference of the tree and two loop amplitudes also
enters at that order. Negative widths have
also been obtained for $J/\psi\to3\gamma$ at NLO~\cite{Feng:2012by}
and $\eta_c\to\gamma\gamma$ at NNLO~\cite{Maxia:2026fbz}.
For each model, we quote NLO branching fractions and event
yields only for channels in which the NLO decay width remains
positive.

Finally, we estimate the event yields for
$\Tbc\to H+\gamma$ at the LHC.
In the narrow width approximation we have
\begin{equation}
 N_{H\gamma}=\mathcal L\,
 \sigma[pp\to\Tbc^{J^{PC}}(n)+X]\,
 \mathrm{Br}[\Tbc^{J^{PC}}(n)\to H+\gamma].
 \label{eq:events}
\end{equation}
We take the $\Tbc$ production yields from Table~II of
Feng \textit{et al.}~\cite{Feng:2026lmr} for $pp$ collisions at
$\sqrt{s}=13$ TeV with an integrated luminosity of
$3~\mathrm{ab}^{-1}$. The cuts on the tetraquark are
$10\leq p_T\leq60~\GeV$ and $|y|\leq2.2$.
The production yields are based on the CT18LO parton
distributions and the corresponding running coupling, with the
renormalization and factorization scales set to the transverse
mass of the tetraquark. We combine
each yield with the NLO branching fraction for the same state
in the same model at $\mu_R=M$. The results are listed in
Table~\ref{tab:yield}.

The yields scale inversely with the assumed total width. We
estimate them separately for each state. Some states with the
same $J^{PC}$ in Ref.~\cite{Feng:2026lmr} are separated by less
than the reference width. In such cases the interpretation of
an invariant mass distribution would require a study of possible
interference between neighboring resonances.

In both models the most copiously produced state is
$\Tbc^{2^{++}}(\mathrm{I})$. Its production yield exceeds that
of $\Tbc^{0^{++}}(\mathrm{I})$ by factors of $1.6$ and $2.4$
in Models~I and II, respectively. The ordering is reversed in
the $\Upsilon+\gamma$ final state. The branching fraction
for the scalar state is larger by factors of $5.8$ and $15.4$,
respectively. We thus expect $2.132\times10^3$ and
$6.366\times10^4$ radiative decays of the scalar state, compared
with $5.829\times10^2$ and $9.896\times10^3$ of the tensor state.
Even for the scalar states, the state with the largest decay
width need not give the largest yield. In Model~II the
$\Upsilon+\gamma$ width of state~II is $28\%$ larger than that
of state~I, but its production yield is only $22\%$ as large.

\clearpage
\begin{table}[!ht]
\centering
\caption{Expected event yields for $\Tbc\to H+\gamma$ in $pp$ collisions at
$\sqrt{s}=13$ TeV and $\mathcal L=3~\mathrm{ab}^{-1}$.
The $\Tbc$ production yields are taken from Table~II of Ref.~\cite{Feng:2026lmr}.
For $\Tbc^{1^{+-}}$, $(H_c,H_b)=(\eta_c,\eta_b)$, and for the
other states, $(H_c,H_b)=(J/\psi,\Upsilon)$.}
\label{tab:yield}
\def\baselinestretch{1.0}\small\setlength{\tabcolsep}{5pt}\renewcommand{\arraystretch}{1.13}
\resizebox{\linewidth}{!}{\begin{tabular}{@{}cccccccc@{}}
\toprule
 & & \multicolumn{2}{c}{$N_{\rm prod}/10^4$} & \multicolumn{2}{c}{$H_c+\gamma$} & \multicolumn{2}{c}{$H_b+\gamma$} \\
\cmidrule(lr){3-4}\cmidrule(lr){5-6}\cmidrule(lr){7-8}
Parent & State~$n$ & Model I & Model II & Model I & Model II & \makebox[60.63625pt]{Model I} & \makebox[60.63625pt]{Model II} \\
\midrule
\multirow[c]{4}{*}{$\Tbc^{0^{++}}$} & I & $4800$ & $10000$ & $6.103\times10^{-2}$ & $2.578$ & $2.132\times10^{3}$ & $6.366\times10^{4}$ \\
 & II & $810$ & $2200$ & --- & $0.832$ & $25.273$ & $1.788\times10^{4}$ \\
 & III & $71$ & $2100$ & $2.850\times10^{-3}$ & $2.269\times10^{-2}$ & $37.038$ & $1.256\times10^{3}$ \\
 & IV & $29$ & $930$ & $4.006\times10^{-3}$ & $0.411$ & $84.348$ & $6.867\times10^{3}$ \\
\cmidrule(lr){1-8}
\multirow[c]{2}{*}{$\Tbc^{1^{++}}$} & I & $1400$ & $2500$ & $3.301\times10^{-2}$ & $0.115$ & --- & --- \\
 & II & $1.400$ & $2100$ & --- & $6.622\times10^{-2}$ & --- & --- \\
\cmidrule(lr){1-8}
\multirow[c]{4}{*}{$\Tbc^{1^{+-}}$} & I & $51$ & $170$ & $1.547\times10^{-5}$ & $8.609\times10^{-2}$ & $17.768$ & $6.027\times10^{2}$ \\
 & II & $16$ & $140$ & $1.370\times10^{-3}$ & $1.907\times10^{-3}$ & $14.070$ & $4.475\times10^{2}$ \\
 & III & $1.200$ & $3.100$ & $1.085\times10^{-5}$ & $1.103\times10^{-5}$ & --- & $0.298$ \\
 & IV & $0.370$ & $1.800$ & $2.168\times10^{-6}$ & $1.515\times10^{-5}$ & --- & --- \\
\cmidrule(lr){1-8}
\multirow[c]{2}{*}{$\Tbc^{2^{++}}$} & I & $7600$ & $24000$ & $0.478$ & $4.980$ & $5.829\times10^{2}$ & $9.896\times10^{3}$ \\
 & II & $7$ & $10000$ & $5.755\times10^{-6}$ & $0.814$ & $0.103$ & --- \\
\bottomrule
\end{tabular}}
\end{table}

For $\Tbc^{0^{++}}(\mathrm{I})\to\Upsilon+\gamma$, the two
yield estimates differ by a factor of about 30. Only a factor
of 2.1 comes from production. Most of the difference is due
to the decay widths. In Model~I the interference cancels
about $78\%$ of the sum of the diagonal terms at NLO, whereas
the corresponding reduction in Model~II is only $7\%$.
The model dependence of the decay width is thus amplified by
destructive interference in Model~I.

The $J/\psi+\gamma$ yields are much smaller. Even for
$\Tbc^{2^{++}}(\mathrm{I})$ in Model~II, the production of
$2.4\times10^8$ tetraquarks gives only about five such decays.
For $\Tbc^{1^{+-}}\to\eta_b+\gamma$ the largest yields are
about 18 and 603 in Models~I and II, respectively. A search
for these decays would require a separate reconstruction
of the $\eta_b$.

To illustrate the prospects for a search in the
$\mu^+\mu^-\gamma$ invariant mass spectrum, we use
$\mathrm{Br}(\Upsilon\to\mu^+\mu^-)=2.48\%$ and
$\mathrm{Br}(J/\psi\to\mu^+\mu^-)=5.961\%$~\cite{ParticleDataGroup:2024cfk}.
For $\Tbc^{0^{++}}(\mathrm{I})\to\Upsilon+\gamma$ we obtain
about 53 and 1580 $\mu^+\mu^-\gamma$ events in Models~I and II,
respectively. For $\Tbc^{2^{++}}(\mathrm{I})\to\Upsilon+\gamma$
the corresponding numbers are 14 and 245.

\clearpage
\section{Summary}\label{sec:summary}

In this work we have calculated the NLO QCD corrections to the
radiative decays of $S$-wave $\Tbc$ states into heavy quarkonia
within the framework of NRQCD factorization. We have derived analytic expressions
for all 24 diagonal and 28 independent interference coefficients
through NLO and evaluated the master integrals numerically. The ultraviolet and infrared poles cancel in all
the SDCs after renormalization and matching.

Using two sets of four quark matrix elements, we find that the
interference among different spin and color configurations has
a pronounced effect on the scalar decay widths. For the tensor
states it enhances the LO widths of state~I and suppresses those
of state~II in both models. At the central scale the NLO
corrections to $\Tbc^{2^{++}}(\mathrm{I})\to J/\psi+\gamma$
are about $80\%$ in both models, whereas the corrections to
$\Tbc^{2^{++}}(\mathrm{I})\to\Upsilon+\gamma$ are $9\%$ and
$40\%$ in Models~I and II, respectively. In most decay channels,
the NLO QCD corrections substantially reduce the renormalization
scale dependence of the widths.
For several decays, in particular $\Tbc^{1^{++}}\to\Upsilon+\gamma$,
higher order corrections are needed to obtain reliable predictions.

Combining the $\Tbc$ production yields at the LHC with our NLO
branching fractions, we find that the largest $\Upsilon+\gamma$
yield comes from $\Tbc^{0^{++}}(\mathrm{I})$ in both models,
although the tensor state is produced more copiously.
For $\sqrt{s}=13$ TeV, $\mathcal L=3~\mathrm{ab}^{-1}$ and the
production cuts specified in Sec.~\ref{sec:pheno}, we obtain
about $2.1\times10^3$ and $6.4\times10^4$ such decays for a
common total width of $0.117~\GeV$. These results favor the
$\Upsilon+\gamma$ channel for searches in the $\mu^+\mu^-\gamma$
invariant mass spectrum. The wave functions at the origin and the
total widths remain major sources of uncertainty.

\section*{Acknowledgments}
The work of Y.-D. Z. and Z.-F. J. is supported by the Young and Middle-aged Scientific and Technological Innovation Team Program for Colleges and Universities of the Hubei Provincial Department of Education under Grant No. T2024029 and by the 2025 Provincial Teaching Reform Research Project of Hubei Provincial
Department of Education under Grant No. 2025468.

\clearpage
\appendix
\section{Analytic Born coefficients}\label{app:lo}
\begingroup
\def\baselinestretch{1.0}\small
\setlength{\jot}{3pt}
\setlength{\abovedisplayskip}{5pt}
\setlength{\belowdisplayskip}{5pt}
\setlength{\abovedisplayshortskip}{4pt}
\setlength{\belowdisplayshortskip}{4pt}
We give the 24 diagonal and 28 independent interference coefficients in
the basis of Table~\ref{tab:basis}. With $r=m_b/(m_b+m_c)$ we use
\begin{equation}
 c_{ab}^{\mathrm{LO}}(\mu_R)=
 \frac{\pi^5\alpha\alpha_s^4(\mu_R)}{m_b^{10}}\,c_{ab}^{(0)}.
 \label{eq:appendix-born}
\end{equation}
The charges $e_c=2/3$ and $e_b=-1/3$ are included. The factor of two for
$a<b$ enters only in the width,
Eq.~\eqref{eq:mix-width}.

For $Q=c,b$ set $x=x_Q$, with $x_c=r$, $x_b=1-r$, $h_c=1$ and $h_b=2$. We define
\begin{equation}
 \Delta=x^2-4x+2,\qquad E=x^2-3x+1,\qquad
 f_Q=\frac{(r/x)^{10}}{3^9 x^2(1-x)^5(3-x)^2\Delta^2}.
 \label{eq:born-common}
\end{equation}
The factor $(r/x)^{10}$ keeps $m_b^{-10}$ common to both flavors. The expressions apply away from propagator poles.

\subsection{\texorpdfstring{$\Tbc^{0^{++}}\to V_Q+\gamma$ and $\Tbc^{1^{+-}}\to\eta_Q+\gamma$}{Scalar and axial decays with one independent amplitude}}\label{sec:born-one}
A single independent helicity amplitude gives a matrix of rank one. Writing
$P_a(x)=\sum_{k=0}^{9}p_{ak}x^k$ with the coefficients below, we obtain
\begin{equation}
 c_{ab}^{(0)}=N_Q f_Q\, d_a d_b\,P_a(x)P_b(x),\qquad
 \begin{array}{c|cc}
 J^{PC}&N_Q&(d_1,d_2,d_3,d_4)\\ \hline
 0^{++}&16h_Q^2 &(\sqrt6,\sqrt2,\sqrt3,1)\\[2pt]
 1^{+-}&\dfrac{72}{(1-x)^2 E^2} &(\sqrt2,\sqrt2,1,1)
 \end{array}
 \label{eq:born-rank-one}
\end{equation}
\par\medskip\noindent\makebox[\linewidth]{\footnotesize
\setlength{\tabcolsep}{4.3pt}\renewcommand{\arraystretch}{.92}
\begin{tabular}{@{}ccc*{10}{r}@{}}
\toprule
$J^{PC}$ & $Q$ & $a$ & $p_{a0}$ & $p_{a1}$ & $p_{a2}$ & $p_{a3}$ & $p_{a4}$ & $p_{a5}$ & $p_{a6}$ & $p_{a7}$ & $p_{a8}$ & $p_{a9}$ \\
\midrule
$0^{++}$ & $c$ & $1$ & $-252$ & $270$ & $712$ & $-593$ & $-707$ & $992$ & $-384$ & $48$ & $0$ & $0$ \\
 &  & $2$ & $84$ & $1046$ & $-3464$ & $3411$ & $-2231$ & $1248$ & $-400$ & $48$ & $0$ & $0$ \\
 &  & $3$ & $252$ & $-558$ & $-232$ & $1217$ & $-685$ & $-320$ & $288$ & $-48$ & $0$ & $0$ \\
 &  & $4$ & $-84$ & $-1334$ & $4712$ & $-5475$ & $3911$ & $-1920$ & $496$ & $-48$ & $0$ & $0$ \\
\cmidrule(l){2-13}
 & $b$ & $1$ & $126$ & $60$ & $-907$ & $854$ & $-100$ & $-200$ & $93$ & $-12$ & $0$ & $0$ \\
 &  & $2$ & $-210$ & $-716$ & $3221$ & $-2982$ & $1232$ & $-372$ & $97$ & $-12$ & $0$ & $0$ \\
 &  & $3$ & $-126$ & $228$ & $283$ & $-974$ & $916$ & $-220$ & $-33$ & $12$ & $0$ & $0$ \\
 &  & $4$ & $210$ & $1004$ & $-4037$ & $3534$ & $-1184$ & $288$ & $-85$ & $12$ & $0$ & $0$ \\
\midrule
$1^{+-}$ & $c$ & $1$ & $-504$ & $2172$ & $-332$ & $-10236$ & $17992$ & $-12313$ & $3268$ & $166$ & $-239$ & $32$ \\
 &  & $2$ & $-168$ & $1604$ & $-6340$ & $13596$ & $-17464$ & $14001$ & $-7104$ & $2242$ & $-405$ & $32$ \\
 &  & $3$ & $504$ & $-2172$ & $-340$ & $14556$ & $-28120$ & $23305$ & $-9124$ & $1322$ & $95$ & $-32$ \\
 &  & $4$ & $168$ & $-1604$ & $6436$ & $-14268$ & $19240$ & $-16257$ & $8544$ & $-2674$ & $453$ & $-32$ \\
\cmidrule(l){2-13}
 & $b$ & $1$ & $504$ & $-1512$ & $-4328$ & $22908$ & $-35366$ & $25610$ & $-9233$ & $1420$ & $1$ & $-16$ \\
 &  & $2$ & $168$ & $376$ & $-7592$ & $24132$ & $-34058$ & $25362$ & $-10599$ & $2492$ & $-309$ & $16$ \\
 &  & $3$ & $-504$ & $1512$ & $5096$ & $-27804$ & $46694$ & $-37658$ & $15473$ & $-2956$ & $143$ & $16$ \\
 &  & $4$ & $-168$ & $-376$ & $7208$ & $-21732$ & $28682$ & $-19938$ & $8007$ & $-1916$ & $261$ & $-16$ \\
\bottomrule
\end{tabular}
}

\clearpage
\subsection{\texorpdfstring{$\Tbc^{1^{++}}\to V_Q+\gamma$ and $\Tbc^{2^{++}}\to V_Q+\gamma$}{Axial and tensor decays to a vector meson}}\label{sec:born-two}
For the two $C$-even sectors with $J=1,2$, the color configurations lead to a real symmetric
$2\times2$ matrix. To display its positive semidefinite structure, we define
\begin{equation}
 (w_1,w_2)=(\sqrt{2},-1),\qquad
 (\lambda_{c1},\lambda_{c2})=(0,12),\qquad
 (\lambda_{b1},\lambda_{b2})=(3,51).
 \label{eq:born-color}
\end{equation}
With $n_1=3$ and $n_2=1$, the result is
\begin{align}
 c_{ab}^{(0)}&=
 \frac{128 n_J f_Q}{h_Q^2 Z_J}\,w_a w_b
 \bigl[X_{Ja}X_{Jb}+4T_J\bigr],\label{eq:born-pair}\\
 X_{Ja}&=2U_J+\lambda_{Qa}L_J Z_J .
 \label{eq:born-X}
\end{align}
Here $L=x(x-3)\Delta$. For $\Tbc^{1^{++}}$ we find
\begin{equation}
 \begin{aligned}
 L_1&=L,\qquad Z_1=4x^2(1-x)^2+(3x-2)^2,\\
 U_1&=2x^8+2x^7-79x^6+247x^5-234x^4-133x^3+484x^2-358x+84,\\
 T_1&=(1-x)^2(2-x)^2
 (9x^5-25x^4-26x^3+26x^2+68x-42)^2.
 \end{aligned}
 \label{eq:born-axial}
\end{equation}
For $\Tbc^{2^{++}}$ the corresponding functions are
\begin{equation}
 \begin{aligned}
 L_2&=(x-2)L,\qquad Z_2=4(1-x)^2+3,\\
 U_2&=28x^7-244x^6+854x^5-1556x^4+1424x^3-265x^2-466x+210,\\
 T_2&=12\bigl[(1-x)^4+8(1-x)^2+6\bigr]
 (11x^4-58x^3+71x^2+13x-21)^2.
 \end{aligned}
 \label{eq:born-tensor}
\end{equation}
Since $Z_J>0$ and $T_J\geq0$, both diagonal entries are nonnegative. The determinant is
\begin{equation}
 c_{11}^{(0)}c_{22}^{(0)}-\bigl(c_{12}^{(0)}\bigr)^2
 =8\left(\frac{128 n_J f_Q}{h_Q^2}\right)^2
 (\lambda_{Q1}-\lambda_{Q2})^2 L_J^2 T_J .
 \label{eq:born-determinant}
\end{equation}
All $2\times2$ minors vanish identically for the sectors in Eq.~\eqref{eq:born-rank-one}.

Equations~\eqref{eq:born-rank-one} and \eqref{eq:born-pair}
also give all 28 independent interference terms for $\Tbc$,
which were not tabulated in Ref.~\cite{Yang:2026bjy}.
\endgroup

\clearpage
\interlinepenalty=10000

\end{document}